\documentclass[aps,prapplied,reprint,superscriptaddress,amsmath,amssymb,floatfix]{revtex4-2}

\usepackage[T1]{fontenc}
\usepackage{mathptmx}
\usepackage{graphicx}
\usepackage{booktabs}
\usepackage{bm}
\usepackage{xcolor}
\usepackage[colorlinks=true,linkcolor=blue!60!black,citecolor=blue!60!black,urlcolor=blue!60!black]{hyperref}
\hypersetup{
  pdfauthor={Pavel Chuklanov},
  pdftitle={Hardware-Aware Quantum Compilation for Mixed-Sign Multilevel Retail Pricing},
  pdfkeywords={Quantum compilation; Quantum annealing; QAOA; Walsh-Hadamard transform; Domain-wall encoding; ADMM; Mixed-sign spin glass; Retail pricing}
}

\DeclareMathOperator{\DR}{DR}
\DeclareMathOperator{\diag}{diag}

\DeclareMathOperator{\Var}{Var}

\newcommand{\norm}[1]{\lVert #1 \rVert}
\newcommand{\abs}[1]{\lvert #1 \rvert}

\newcommand{\subpanel}[3]{%
  \begin{minipage}[t]{#1}%
    \vspace{0pt}%
    {\raggedright\small\bfseries (#2)\par}\vspace{1pt}%
    \centering%
    \includegraphics[width=\linewidth]{#3}%
  \end{minipage}%
}

\begin{document}

\title{Hardware-Aware Quantum Compilation for Mixed-Sign Multilevel Retail Pricing}

\author{Pavel Chuklanov}
\email{chuklanov.pavel@gmail.com}
\affiliation{Moscow Institute of Physics and Technology, Institutsky lane 9, Dolgoprudny, Moscow region, 141700, Russia}

\date{\today}

\begin{abstract}
Multilevel retail pricing with competing substitute (cannibalization) and complementary (halo) cross-elasticities defines a frustrated spin system under global linear constraints. We simulate its compilation, classically, for quantum annealers (simulated annealing on quantized, noisy Ising Hamiltonians) and for gate-model processors running the quantum alternating operator ansatz (QAOA). Quadratic penalty encodings lose accuracy through four mechanisms: finite-precision erasure of couplings, slow single-flip Metropolis mixing, chain breaks after minor embedding, and SWAP routing with gate and readout errors. We bound the error of quadratic truncation with a tight Walsh--Hadamard inequality and construct penalty-free surjective binary codes for every integer $K\ge 3$. We also derive the analog noise floor that penalties must exceed, split global constraints into two sparse blocks, and use a domain-wall mixer that preserves feasibility. On Dominick's scanner-data instances with $20$-level coupling quantization, surjective codes keep $100\%$ feasibility and a mean profit ratio of $0.909$. On the unembedded logical graph, two-block splitting lowers the mean penalized optimality gap from $48.57\%$ (augmented-Lagrangian QUBO) to $3.88\%$; a single embedded iteration is feasible in only $50\%$ of runs. In simulated Pegasus embeddings, energy-minimizing chain decoding lowers the apparent gap of the dense formulation from $52.6\%$ to $14.9\%$ while $70.0\%$ of its chains are broken. On a simulated heavy-hexagonal lattice, warm-started two-spin QAOA needs up to $5.18\times$ fewer routed CNOT gates than one-hot QAOA. Exact classical solvers and CPU metaheuristics remain more accurate. These results describe compilation costs and failure boundaries; they do not show a quantum speedup.
\end{abstract}

\maketitle

\section{Introduction}
\label{sec:intro}

With cross-product demand interactions, discrete multilevel retail pricing is a combinatorial optimization problem on the simplotope $\Delta_K^M$, the $M$-fold product of $K$-state simplices~\cite{ito2017prescriptive,he2024simplotope}. Portfolio allocation, scheduling, and resource assignment have the same constrained multilevel structure. When a category is managed for a single period ($T=1$), each of $M$ stock-keeping units (SKUs) selects from $K$ discrete price levels, balancing own-margin gains $\pi_{i,k}$ against cross-price couplings $Q_{ij}$ and global promotional or discount (markdown) constraints. Empirical decompositions of promotion effects find brand switching between substitutes ($Q_{ij}<0$) and, in some categories, positive net cross-brand effects ($Q_{ij}>0$)~\cite{vanheerde2003bump}. Unconstrained binary pricing ($K=2$) with supermodular profit (equivalently submodular energy minimization, as in linear-demand price-space substitutes) is tractable via linear relaxation and $s$--$t$ graph cuts~\cite{cohen2021multiitem,boros2002pbo}. However, general indefinite binary quadratic programs are NP-hard~\cite{gusmeroli2022biqbin}. In the Dominick's Finer Foods checkout scanner panels~\cite{kilts2013dominicks}, a fraction $f_{\mathrm{halo}}\in[0.37,0.55]$ of the estimated cross-elasticities is positive (halo) and the remainder is negative, so the coupling graph is frustrated~\cite{edwards1975spinglass}. The price ladders are also nonuniform. Mixed-sign couplings, multilevel price ladders, and global linear constraints together define the problem class whose compilation we study. Previous quantum studies of customer and retail data use linear Ising penalties for binary cardinality constraints without multilevel halo couplings~\cite{mirkarimi2024prr,mirkarimi2024njp}, or penalized one-hot annealing for pricing without global constraints or finite-precision noise~\cite{perezcastillo2026pricing}.

We model four mechanisms, shown in Fig.~\ref{fig:compilation_physics}, by which penalty-based quadratic unconstrained binary optimization (QUBO) formulations~\cite{lucas2014ising} lose accuracy on analog quantum annealers~\cite{kadowaki1998qa,albash2018adiabatic,king2023critical} and on gate-model processors running the quantum alternating operator ansatz (QAOA)~\cite{farhi2014qaoa,hadfield2019qaoa}. Unary one-hot (OH, $K$ qubits per SKU) and domain-wall (DW, $K-1$) encodings~\cite{chancellor2019domainwall,sawaya2023encodings} expand the number of inter-SKU couplers as $O(K^2)$ and exceed native hardware connectivity. When local and global feasibility penalties raise the Ising dynamic range to $10^5\text{--}10^6$, finite-precision quantization rounds most objective couplings to zero; for the penalized encodings of Table~\ref{tab:encodings_main}, $\varepsilon_{\mathrm{erase}}\ge 98.6\%$. Under a global coupling scale, finite-precision quantization rounds weak couplings to zero~\cite{he2026finiteprecision}. Inflated penalties and binary slack variables for inequalities~\cite{djidjev2023inequality} also create many metastable local minima. These penalty barriers slow single-flip Metropolis mixing (Sec.~\ref{sec:spectral_barriers}), and penalized QAOA circuits lose weight on the feasible subspace (Sec.~\ref{sec:qaoa}). On sparse Pegasus~\cite{boothby2020pegasus}, Zephyr~\cite{boothby2021zephyr}, and superconducting heavy-hexagonal (Heavy-Hex) lattices~\cite{chamberland2020heavyhex}, constraint cliques require long minor-embedding chains~\cite{cai2014minorminer} or extensive SWAP routing that compounds gate and readout errors~\cite{li2019sabre}. Correcting one mechanism alone can worsen another. Lower penalty weights without a noise-floor calibration reduce feasibility (Sec.~\ref{sec:noisefloor}). Compact binary codes without a bound on the higher-order Walsh--Hadamard terms can move the optimum (Sec.~\ref{sec:walsh}). Weak chain couplings break chains, so much of the optimization is done by the classical decoder (Sec.~\ref{sec:admm}).

Several recent studies address parts of this problem. Domain-wall encodings reduce logical qubit counts~\cite{chancellor2019domainwall}, binary two-spin encodings use $\lceil\log_2 K\rceil$ spins per variable~\cite{dossantos2024twospin}, and post-hoc compression narrows Ising coupling ranges~\cite{mucke2025compression}. Linear or unbalanced penalties~\cite{mirkarimi2024prr,montanez2024unbalanced} and augmented-Lagrangian schemes~\cite{cellini2024qalbp} moderate global-constraint penalty weights. Hardware studies trace chain-break noise and clique exhaustion on Pegasus and Zephyr graphs~\cite{lozano2026penaltyfree,jeong2025embedding}, and tests of the alternating direction method of multipliers (ADMM) evaluate hybrid decompositions under matched classical budgets~\cite{gambella2020admm,hossain2026admm}. In gate compilation, polynomial-dimensional dynamical Lie algebras classify structured $XY$ mixers~\cite{kordonowy2026liealgebra}, on IBM Heron hardware, landscape compression in constrained QAOA tracks feasibility loss~\cite{meliksetian2026landscape}, and warm-started or digitized counterdiabatic circuits reduce depth~\cite{egger2021warmstart,chandarana2022dcqaoa}. Classical feasibility projectors and energy-minimizing chain decoders can also hide hardware limits~\cite{lozano2026penaltyfree,hossain2026admm}.

First, we prove the tight quadratic truncation bound $0\le\Delta\Pi\le 2\norm{\widehat{\Pi}^{(\ge 3)}}_1$ and construct penalty-free (intra-SKU penalty $C_p\equiv 0$) surjective binary codes for every integer $K\ge 3$. On uniform discount ladders with bilinear couplings, these codes carry no Walsh weight above second order; on nonuniform empirical ladders, optimizing the codebook reduces this weight. Second, a noise-floor model without fitted parameters gives the penalty saturation ceilings $\alpha_{\max}^{\mathrm{OH}}(K)=2/(K-2)$ and $\alpha_{\max}^{\mathrm{DW}}\equiv 4.0$. Exact diagonalization shows that penalty inflation and binary slack bits reduce the Metropolis spectral gap by factors of up to $6.23\times 10^6$. Third, for global linear constraints, a sparse two-block ADMM removes penalty cliques and slack variables. Simulated Pegasus and Zephyr embeddings show that energy-minimizing decoding on the host CPU hides chain-break fractions of $70.0\text{--}74.5\%$. Fourth, on routed Heavy-Hex circuits, we compare a domain-wall $XY$ mixer with warm-started two-spin QAOA under depolarizing and readout noise, with and without Richardson zero-noise extrapolation (ZNE)~\cite{temme2017zne,giurgicatiron2020zne}. We also test warm-started QAOA on instances whose linear-programming (LP) relaxation has no integral component, and we locate the gate error at which single-qubit counterdiabatic terms outperform two-qubit ones. All results are classical simulations; we did not run on quantum hardware. We make no claim of quantum speedup. Exact classical solvers~\cite{huangfu2018highs} and single-core CPU metaheuristics remain more accurate, and we study compilation costs and failure boundaries~\cite{abbas2024challenges,tasseff2024emerging}. Section~\ref{sec:formulation} introduces the pricing model, spin encodings, and noise model. Section~\ref{sec:walsh} derives the Walsh--Hadamard bound and the surjective codes, and Sec.~\ref{sec:noisefloor} derives the analog noise floor and the mixing barriers. Sparse two-block ADMM and chain-break decoding follow in Sec.~\ref{sec:admm}, gate-model Heavy-Hex and fractional-LP benchmarks in Sec.~\ref{sec:qaoa}, and conclusions in Sec.~\ref{sec:discussion}. Derivations and extended tables are in the Supplemental Material~\cite{SupplementalMaterial}.
\section{Model and Compilation Framework}
\label{sec:formulation}

\subsection{Mixed-Sign Multilevel Pricing and Ising Mapping}

We study single-period tiered pricing for $M$ SKUs indexed by $i,j \in \{1,\dots,M\}$~\cite{ito2017prescriptive}, where each SKU selects one price level $k_i \in \{0,\dots,K-1\}$ from a uniform or nonuniform price ladder $p_{i,0},\dots,p_{i,K-1}$ ordered from the base (regular) price ($k=0$) to progressively deeper discounts. On the simplotope $\Delta_K^M = \{\bm{z} \in \{0,1\}^{MK} : \sum_{k=0}^{K-1} z_{i,k} = 1\;\forall i\}$~\cite{he2024simplotope}, profit maximization has the form
\begin{equation}
\begin{split}
\max_{\bm{z} \in \Delta_K^M}\; \Pi(\bm{z})
&= \sum_{i=1}^{M} \sum_{k=0}^{K-1} \pi_{i,k} z_{i,k} \\
&\quad + \sum_{1 \le i < j \le M} Q_{ij} \sum_{k,l=0}^{K-1} P_{kl} z_{i,k} z_{j,l},
\end{split}
\label{eq:retail_obj}
\end{equation}
subject to $m$ linear constraints $\bm{A}\bm{z} \le \bm{b}$ (or $\bm{A}\bm{x} \le \bm{b}$ and cardinality $\sum_{i=1}^{M} x_i = A$ for binary indicators $\bm{x}\in\{0,1\}^M$ at $K=2$). Here $\pi_{i,k}$ is the own-margin profit for SKU $i$ at level $k$, and $W_{ij}(k,l) = Q_{ij} P_{kl}$ links levels through the bilinear or nonadditive kernel $P_{kl}$; negative $Q_{ij} < 0$ marks substitute cannibalization, whereas positive $Q_{ij} > 0$ marks complementary halo~\cite{vanheerde2003bump,ito2017prescriptive}. As noted in Sec.~\ref{sec:intro}, the supermodular case ($Q_{ij} \ge 0$, $P_{kl}\ge 0$) at $K=2$, $m=0$ is solvable by linear relaxation and $s$--$t$ graph cuts~\cite{cohen2021multiitem,boros2002pbo}. Mixed-sign couplings frustrate the graph. Linear Ising penalties need not enforce a constraint exactly~\cite{mirkarimi2024prr,mirkarimi2024njp}.

Hardware compilation encodes each SKU into $n_q(K)$ bits, giving $\bm{x} \in \{0,1\}^N$ ($N = M n_q(K)$). After folding the diagonal penalties via $x_a^2 = x_a$, the quadratic objective function $E(\bm{x}) = -\Pi(\bm{x}) + E_{\mathrm{pen}}(\bm{x}) = \sum_{a=1}^{N} c_a x_a + \sum_{1 \le a < b \le N} c_{ab} x_a x_b$~\cite{lucas2014ising} is mapped via $x_a = (1 + s_a)/2$ ($s_a \in \{-1,+1\}$) to
\begin{equation}
H(\bm{s}) = \sum_{a=1}^{N} h_a s_a + \sum_{1 \le a < b \le N} J_{ab} s_a s_b + E_{\mathrm{const}},
\label{eq:ising_map}
\end{equation}
with $J_{ab} = c_{ab}/4$, $h_a = c_a/2 + \frac{1}{4}\sum_{b \neq a} c_{\min(a,b),\max(a,b)}$, and constant offset $E_{\mathrm{const}}$.

\subsection{Spin Encodings and Empirical Benchmarks}

\begin{figure*}[t]
\centering
\includegraphics[width=\textwidth]{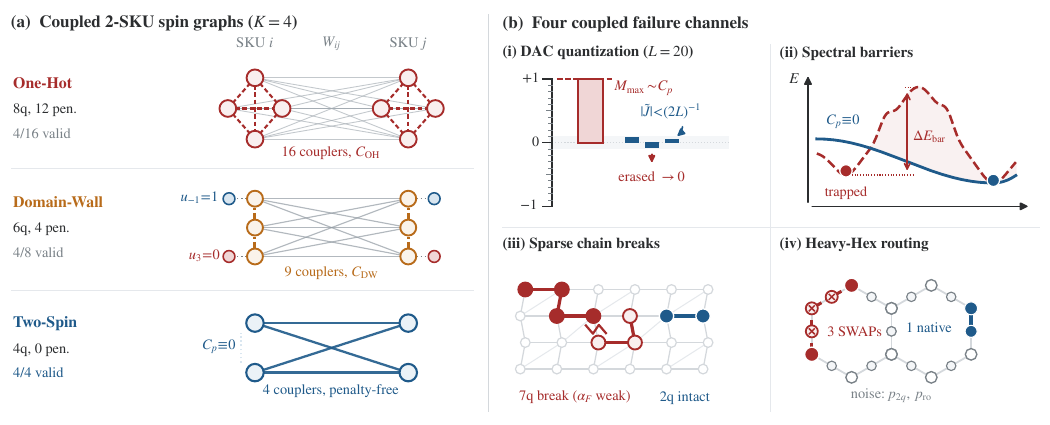}
\caption{Spin encodings and the four modeled error mechanisms. (a)~Two-SKU graphs at $K=4$: one-hot ($8$ qubits, $12$ penalty edges $C_{\mathrm{OH}}$, $16$ inter-SKU couplers, $4/16$ valid per SKU), domain-wall ($6$ qubits, $4$ chain edges $C_{\mathrm{DW}}$ with fixed boundaries, $9$ inter-SKU couplers, $4/8$ valid), and penalty-free two-spin ($4$ qubits, $C_p \equiv 0$, $4$ couplers, $4/4$ valid). (b)~Four error mechanisms: erasure by $L=20$ digital-to-analog converter (DAC) quantization, energy barriers from penalties and slack bits, chain breaks on sparse lattices, and Heavy-Hex SWAP routing with gate and readout noise.}
\label{fig:compilation_physics}
\end{figure*}

Figure~\ref{fig:compilation_physics}(a) compares one-hot, domain-wall, and two-spin encodings at $K=4$. \emph{One-hot} (OH)~\cite{lucas2014ising,perezcastillo2026pricing} assigns $n_q = K$ qubits ($z_{i,0},\dots,z_{i,K-1}$) to a penalty clique of $\binom{K}{2}$ edges ($C_{\mathrm{OH}}$), leaving a feasible fraction $K/2^K$. \emph{Domain-wall} (DW)~\cite{chancellor2019domainwall,berwald2023domainwall} uses zero-indexed qubits $u_{i,0},\dots,u_{i,K-2}$ and fixed virtual boundaries $u_{i,-1}\equiv 1$ and $u_{i,K-1}\equiv 0$, so $z_{i,k} = u_{i,k-1} - u_{i,k}$ for $k \in \{0,\dots,K-1\}$, while a chain of $(K-2)$ edges ($C_{\mathrm{DW}}$) enforces $u_{i,0} \ge \dots \ge u_{i,K-2}$ and raises feasibility to $K/2^{K-1}$. Alternatively, \emph{two-spin}~\cite{dossantos2024twospin} and compact binary~\cite{sawaya2023encodings} or surjective codes pack $K$ levels into $n_q = \lceil\log_2 K\rceil$ qubits with $C_p \equiv 0$ and $100\%$ local feasibility. Section~\ref{sec:walsh} bounds their quadratic truncation error.

To benchmark these encodings on realistic mixed-sign structure, we draw empirical instances from four Dominick's Finer Foods scanner categories~\cite{kilts2013dominicks}: Beer ($M=50$), Canned Soup ($M=50$), Orange Juice ($M=11$), and Tuna ($M=7$). Sparse orthogonal-matching-pursuit cross-elasticities exhibit $f_{\mathrm{halo}} \in [0.370, 0.553]$, triangle frustration $0.43\text{--}0.50$, and nonuniform price ladders; the same sign analysis for the dunnhumby and UCI Online Retail data is given in the Supplemental Material~\cite{SupplementalMaterial} (Sec.~S2, Table~S1). The cross-elasticities are descriptive estimates; they do not identify causal demand responses.

\subsection{Analog Noise Model, Failure Channels, and Simulation Protocol}

We model four error mechanisms of the compiled problem [Fig.~\ref{fig:compilation_physics}(b)]. \emph{(i) Analog quantization and erasure.} Let $\mathcal{C}_{\mathrm{Ising}} = \{h_a, J_{ab}\}$ be the nonzero coefficients of Eq.~\eqref{eq:ising_map}, $M_{\max} = \max_{c \in \mathcal{C}_{\mathrm{Ising}}}\abs{c}$ the global Ising scale, and $\mathcal{J}_{\mathrm{obj}} \subseteq \{J_{ab}\}$ the nonzero cross-price couplings excluding penalties; after normalization $\tilde{c} = c/M_{\max} \in [-1,1]$, these coefficients undergo $L$-level symmetric digital-to-analog converter (DAC) quantization $\tilde{c}_q = \operatorname{round}(L\tilde{c})/L$ (baseline $L=20$, control $L=40$) plus Gaussian control error ($\sigma_h = 0.05$, $\sigma_J = 0.02$)~\cite{albash2018adiabatic,pearson2019analog,albash2019analog,mucke2025compression,he2026finiteprecision}. Signal dynamic range and objective erasure are
\begin{equation}
\DR_{\mathrm{sig}} = \frac{M_{\max}}{\operatorname{median}_{\mathcal{J}_{\mathrm{obj}}}\abs{J}},
\quad
\varepsilon_{\mathrm{erase}} = \frac{\abs{\{J \in \mathcal{J}_{\mathrm{obj}} : \tilde{J}_q = 0\}}}{\abs{\mathcal{J}_{\mathrm{obj}}}},
\label{eq:dr_def}
\end{equation}
where large penalties inflate $M_{\max}$ and $\DR_{\mathrm{sig}}$, driving $\varepsilon_{\mathrm{erase}} \to 1$ as couplings round to zero.

\emph{(ii) Energy barriers and slow mixing.} Penalty walls and binary slack bits increase the number $N_{\min}$ of spurious single-flip local minima. These barriers reduce the Metropolis spectral gap $\gamma_{\mathrm{Metro}}$ (Sec.~\ref{sec:noisefloor})~\cite{metropolis1953equation,levin2017markov}. \emph{(iii) Minor embedding and chain breaks.} The sparse Pegasus $P_{16}$~\cite{boothby2020pegasus} and Zephyr $Z_{15}$~\cite{boothby2021zephyr} lattices force dense cliques into long chains (physical qubit count $N_{\mathrm{phys}}$, maximum chain length $\ell_{\max}$). Raising the chain strength $\alpha_F$ reduces the chain-break fraction ($f_{\mathrm{cb}}$) only by inflating $M_{\max}$ for channel~(i) (Sec.~\ref{sec:admm})~\cite{cai2014minorminer,lozano2026penaltyfree,jeong2025embedding}. \emph{(iv) Gate routing and readout noise.} The planar connectivity of IBM Heavy-Hex~\cite{chamberland2020heavyhex} forces SWAP routing of the QAOA couplings~\cite{farhi2014qaoa,hadfield2019qaoa}. We measure this overhead by the number $N_{\mathrm{CX}}$ of controlled-NOT gates (CNOT, also written CX) and by the two-qubit depth $d_{2q}$. This overhead amplifies gate error ($p_{2q}$), readout error ($p_{\mathrm{ro}}$), and shot noise at budget $N_{\mathrm{shots}}$ (Sec.~\ref{sec:qaoa})~\cite{li2019sabre}.

All $P_{16}$, $Z_{15}$, and Heavy-Hex results are classical simulations with a noise model; we did not run on a quantum processing unit (QPU). Analog Hamiltonians are sampled by deterministic single-threaded simulated annealing (SA) as implemented in D-Wave's \texttt{dwave-neal} package (version in Supplemental Material Sec.~S6)~\cite{kirkpatrick1983annealing}. This emulation captures precision loss and embedding overhead but not quantum dynamics, so chain-break statistics and feasibility may differ on hardware. Routed gate circuits use exact statevector or stochastic depolarizing trajectories. Following the benchmarking recommendations of Refs.~\cite{abbas2024challenges,tasseff2024emerging}, we run all iterative solvers single-threaded with equal CPU wall-clock budgets. We compare them with exact mixed-integer linear programming (MILP, \texttt{HiGHS})~\cite{huangfu2018highs}, Tabu search, and swap simulated annealing (Swap-SA). We report typical performance as mean $\pm$ standard deviation (std) or as median and interquartile range (IQR), report extreme values as min--max ranges, and report feasibility $P_{\mathrm{feas}}$, feasible gap $\mathrm{gap}_{\mathrm{feas}}$, and penalized gap $\mathrm{gap}_{\mathrm{pen100}}$ ($100\%$ for infeasible samples). Gate tests monitor the unconditional approximation ratio $\mathrm{uAR}$ (scoring infeasible bitstrings as zero profit), ground-state probability $P_{\mathrm{gs}}$, and $99\%$-confidence shots-to-solution $\mathrm{TTS}_{99} = \lceil\ln(0.01)/\ln(1-P_{\mathrm{gs}})\rceil$~\cite{albash2018scaling}. SA schedules and Holm--Bonferroni tests appear in the Supplemental Material~\cite{SupplementalMaterial} (Sec.~S6).
\section{Walsh--Hadamard Algebra and Penalty-Free Surjective Codes}\label{sec:walsh}

In one-hot~\cite{lucas2014ising} and domain-wall~\cite{chancellor2019domainwall,berwald2023domainwall} encodings, feasibility penalties inflate $M_{\max}$ and erase the objective function at finite analog precision~\cite{he2026finiteprecision}, while binary spin codes pack $K$ price levels into $r = n_q = \lceil\log_2 K\rceil$ qubits without intra-SKU penalties ($C_p \equiv 0$)~\cite{dossantos2024twospin,sawaya2023encodings}. A Walsh--Hadamard expansion gives a tight bound on the error of truncating the encoded objective at quadratic order.

\subsection{Walsh--Hadamard Truncation Bound and Surjective Codes for All \texorpdfstring{$K\ge 3$}{K>=3}}

\begin{figure*}[tbp]
\centering
\subpanel{0.322\textwidth}{a}{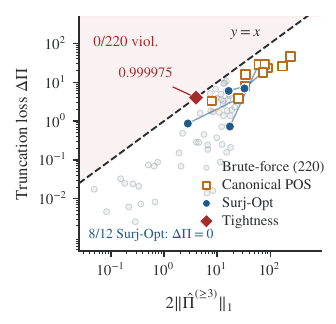}\hfill
\subpanel{0.322\textwidth}{b}{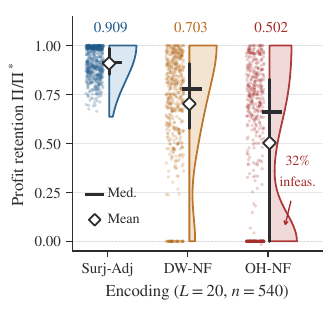}\hfill
\subpanel{0.322\textwidth}{c}{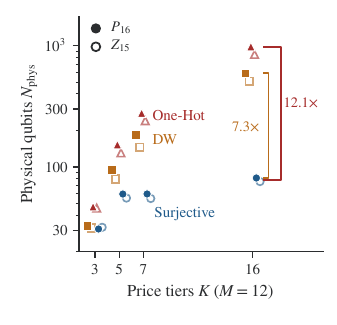}
\caption{Walsh--Hadamard truncation, empirical $L=20$ accuracy, and physical qubit compression. (a)~Truncation loss $\Delta\Pi$ versus the bound $2\norm{\widehat{\Pi}^{(\ge 3)}}_1$ [Eq.~\eqref{eq:walsh_bound}] for $220$ brute-force instances (no violations), for the tightness example (ratio $0.999975$), and for codebooks optimized against the bound (Surj-Opt, Sec.~\ref{sec:walsh}) on $12$ nonuniform point-of-sale (POS) ladders. Only instances with positive loss appear on the log axes; zero-loss instances ($167/220$ brute-force, $8/12$ Surj-Opt) are not shown. (b)~Dominick's $L=20$ profit retention $\Pi/\Pi^*$ across four categories ($K \in \{3,5,7\}$, $n=540$, matching Table~\ref{tab:encodings_main}) for base-tier-duplicated Surj-Adj and heuristic per-SKU noise-floor DW-NF and OH-NF. Here, thick black bars mark IQR, and horizontal ticks mark medians. Diamonds mark means ($0.909$, $0.703$, and $0.502$, printed above each box). (c)~Embedded physical qubits $N_{\mathrm{phys}}(K)$ on Pegasus $P_{16}$ (filled) and Zephyr $Z_{15}$ (open) for the $M=12$ sweep ($7.3\times$ vs.\ DW, $12.1\times$ vs.\ one-hot at $K=16$); markers are offset horizontally for visibility.}
\label{fig:walsh_surjective}
\end{figure*}

Consider a surjective map $\phi: \{-1,+1\}^r \to \{0,\dots,K-1\}$ assigning each spin block $\bm{s}_i$ to a valid price tier $k_i$ with $C_p \equiv 0$. Expanding lifted profit $\widetilde{\Pi}_\phi(\bm{s}) = \Pi(\phi(\bm{s}_1),\dots,\phi(\bm{s}_M))$ in the orthonormal Walsh--Hadamard basis $\chi_S(\bm{s}) = \prod_{u\in S} s_u$~\cite{odonnell2014boolean} gives
\begin{equation}
\widetilde{\Pi}_\phi(\bm{s}) = \sum_{S \subseteq \{1,\dots,rM\}} \widehat{\Pi}(S)\chi_S(\bm{s}) = \widetilde{\Pi}_{\phi,\le 2}(\bm{s}) + \Delta\widetilde{\Pi}_{\phi,>2}(\bm{s}).
\label{eq:walsh_expansion}
\end{equation}
The degree-$\le 2$ part $\widetilde{\Pi}_{\phi,\le 2}(\bm{s})$ defines a native two-local Ising Hamiltonian with zero ancillas, and the remainder $\Delta\widetilde{\Pi}_{\phi,>2}(\bm{s})$ has Walsh $\ell_1$ norm $\norm{\widehat{\Pi}^{(\ge 3)}}_1 = \sum_{\abs{S}\ge 3}\abs{\widehat{\Pi}(S)}$. For any exact maximizer $\bm{k}^*$ of $\Pi$ and decoded maximizer $\bm{k}^*_{\mathrm{quad}} = \phi(\bm{s}^*_{\mathrm{quad}})$ of $\widetilde{\Pi}_{\phi,\le 2}$, the quadratic truncation loss satisfies
\begin{equation}
0 \le \Pi(\bm{k}^*) - \Pi(\bm{k}^*_{\mathrm{quad}}) \le 2\norm{\widehat{\Pi}^{(\ge 3)}}_1.
\label{eq:walsh_bound}
\end{equation}
\emph{Proof.} Since $\abs{\chi_S(\bm{s})}=1$, the triangle inequality gives $\abs{\widetilde{\Pi}_\phi(\bm{s}) - \widetilde{\Pi}_{\phi,\le 2}(\bm{s})} \le \norm{\widehat{\Pi}^{(\ge 3)}}_1 =: \epsilon$ uniformly, and surjectivity supplies a preimage $\bm{s}^*$ of $\bm{k}^*$. Thus $\Pi(\bm{k}^*_{\mathrm{quad}}) \ge \widetilde{\Pi}_{\phi,\le 2}(\bm{s}^*_{\mathrm{quad}}) - \epsilon \ge \widetilde{\Pi}_{\phi,\le 2}(\bm{s}^*) - \epsilon \ge \Pi(\bm{k}^*) - 2\epsilon$. The prefactor $2$ is tight: in the two-SKU, $K=4$ example of Supplemental Material~\cite{SupplementalMaterial}, Sec.~S1.1, the truncation loss reaches $0.999975$ of the bound. As a check of the numerics, the bound holds on all $220$ brute-force instances [Fig.~\ref{fig:walsh_surjective}(a)]. On any uniform discount ladder $d_k = k\Delta$ with bilinear cross-price couplings $W_{ij}(k_i,k_j) = Q_{ij} d_{k_i} d_{k_j}$~\cite{ito2017prescriptive}, binary coding makes $d(\bm{s}_i)$ affine in $\bm{s}_i$, so $\norm{\widehat{W}^{(\ge 3)}}_1 \equiv 0$. At $K=4$ ($r=2$), single-SKU margins also have degree at most $2$, giving zero truncation error alongside $C_p \equiv 0$.

When the tier count $K$ is not a power of two, $2^r - K$ spin states remain unused. The three-bit constraint prohibiting the unused state $(1,1,1)$ at $K=7$ requires $b_0 b_1 b_2 = \frac{1}{8}\prod_{a=0}^2 (1+s_a)$, whose cubic term $\frac{1}{8} s_0 s_1 s_2$ is orthogonal to the quadratic subspace and leaves an $L_2$ residual of $1/8$ (relative $L_2$ error $1/\sqrt{8}$). Controlled level duplication eliminates forbidden states without ancillas or penalty chains. For each integer $K \ge 3$ with $r = \lceil\log_2 K\rceil$, the surjection
\begin{equation}
\phi_w(\bm{b}) = \sum_{a=0}^{r-1} w_a b_a = \sum_{a=0}^{r-2} 2^a b_a + \bigl(K - 2^{r-1}\bigr) b_{r-1}
\label{eq:surj_weights}
\end{equation}
provides $C_p \equiv 0$ and $\norm{\widehat{W}^{(\ge 3)}}_1 \equiv 0$ on every uniform bilinear ladder. For fixed $b_{r-1}$, the lower sum maps bijectively onto $I_0 = \{0,\dots,2^{r-1}-1\}$ at $b_{r-1}=0$ and onto $I_1 = \{K-2^{r-1},\dots,K-1\}$ at $b_{r-1}=1$; since $K - 2^{r-1} \le 2^{r-1}$, these intervals overlap without gaps and cover $\{0,\dots,K-1\}$ with $2^r - K$ doubly represented interior levels $I_0 \cap I_1$. Under $b_{i,a} = (1+s_{i,a})/2$, each discount $d_{\phi_w(\bm{b}_i)}$ remains affine in $\bm{s}_i$, so the bilinear products $W_{ij}$ carry zero weight of order $\ge 3$. Numerical tests for $K \in \{3,\dots,32\}$ confirm that $\phi_w$ is surjective and that the Walsh mass of order $\ge 3$ vanishes to machine precision ($\max \norm{\widehat{W}^{(\ge 3)}}_1 = 1.51 \times 10^{-14}$). At $K=32$ ($r=5$), Eq.~\eqref{eq:surj_weights} compresses logical qubits by $6.20\times$ relative to DW ($5$ vs.\ $31$), inter-SKU couplers by $38.4\times$, and $\DR_{\mathrm{sig}}$ by $132.8\times$ ($516.9$ vs.\ $68{,}646.5$). Optimizing monotone level permutations in $S_8$ ($K=8$) and $S_{16}$ ($K=16$) on nonuniform ladders reduces the truncation bound $2\norm{\widehat{\Pi}^{(\ge 3)}}_1$ by $1.04\text{--}1.17\times$ on empirical retail grids and up to $6.27{\times}/5.35{\times}$ on synthetic balanced ladders (Supplemental Material~\cite{SupplementalMaterial}, Sec.~S3 and Fig.~S1).

\subsection{Empirical \texorpdfstring{$L=20$}{L=20} Accuracy, Nonuniform Ladders, and Physical Qubit Compression}

In practice, retail price ladders are nonuniform. We optimize the surjective codebook against $2\norm{\widehat{\Pi}^{(\ge 3)}}_1$ (Surj-Opt) on $12$ empirical point-of-sale (POS) ladders spanning seven-level retail grids, Dominick's quantiles~\cite{kilts2013dominicks}, and skewed $K \in \{7,10\}$ tiers. Surj-Opt reduces the relative Walsh truncation bound by a mean of $3.79\times$ per ladder (pooled mean $63.4\% \to 15.6\%$, up to $13.7\times$ on Beer $K=5$) and lifts noiseless profit retention from $0.865$ to $0.996$ [Fig.~\ref{fig:walsh_surjective}(a)]. Under $L=20$ analog noise, Surj-Opt retains a $0.910$ profit ratio, outperforming heuristic per-SKU noise-floor DW (DW-NF, $0.684$) by $22.6$ percentage points.

\begin{table}[tbp]
\centering
\caption{Penalty-free surjective codes ($C_p \equiv 0$: base-tier-duplicated Surj-Adj and Eq.~\eqref{eq:surj_weights} interior-duplicated Surj-Lin) versus penalized domain-wall (DW) and one-hot (OH) encodings across four Dominick's categories ($K \in \{3,5,7\}$, $L=20$, $\sigma_h=0.05$, $\sigma_J=0.02$; $n=540$ paired runs across $18$ cells). DW-NF and OH-NF use a heuristic per-SKU noise-floor scaling, not the calibration $\alpha_{\mathrm{NF}}^*$ of Sec.~\ref{sec:noisefloor}. DW (glob.) applies a uniform global penalty, and OH (raw) uses per-SKU penalties without noise-floor scaling. Pooled mean $\pm$ std profit retention $\Pi/\Pi^*$ is reported along with feasibility. Cell aggregates, $K=8$ breakdowns and Holm--Bonferroni tests are given in the Supplemental Material~\cite{SupplementalMaterial} (Secs.~S3 and~S6).}
\label{tab:encodings_main}
\footnotesize
\setlength{\tabcolsep}{3.2pt}
\begin{tabular}{@{}lccccc@{}}
\toprule
Encoding & $n_q$ & $\DR_{\mathrm{sig}}$ & $\varepsilon_{\mathrm{erase}}$ & $\Pi/\Pi^*$ ($L=20$) & Feas. \\
\midrule
Surj-Adj & $\lceil\log_2 K\rceil$ & 2,011 & $91.5\%$ & $0.909 \pm 0.080$ & $100.0\%$ \\
Surj-Lin & $\lceil\log_2 K\rceil$ & 1,307 & $91.8\%$ & $0.879 \pm 0.092$ & $100.0\%$ \\
DW (glob.) & $K-1$ & 9,289 & $100.0\%$ & $0.714 \pm 0.187$ & $100.0\%$ \\
DW-NF & $K-1$ & 7,949 & $99.5\%$ & $0.703 \pm 0.271$ & $91.9\%$ \\
OH-NF & $K$ & 8,014 & $99.5\%$ & $0.502 \pm 0.385$ & $67.6\%$ \\
OH (raw) & $K$ & 4,188 & $98.6\%$ & $0.371 \pm 0.379$ & $72.8\%$ \\
\bottomrule
\end{tabular}
\end{table}

The benchmark in Table~\ref{tab:encodings_main} and Fig.~\ref{fig:walsh_surjective}(b) evaluates four Dominick's categories at $K \in \{3,5,7\}$ and $L=20$ ($n=540$ runs across $18$ cells). We compare the two penalty-free surjective codes with the four penalized DW and OH variants defined in the caption of Table~\ref{tab:encodings_main}. Penalty-free codes hold $100\%$ feasibility, because every codeword decodes to a valid level, and cut $\DR_{\mathrm{sig}}$ by $2.1\text{--}7.1\times$. In the penalized encodings, the penalty-inflated global scale erases the cross-price couplings ($\varepsilon_{\mathrm{erase}} \ge 98.6\%$), and profit retention falls to $0.703\text{--}0.714$ for DW and $0.371\text{--}0.502$ for one-hot. Surj-Adj ($0.909$) and Surj-Lin ($0.879$) retain more profit than all penalized variants. Surj-Adj gains $3.0$ percentage points over Surj-Lin despite a higher $\DR_{\mathrm{sig}}$ ($2{,}011$ vs.\ $1{,}307$). On asymmetric ladders, duplicating the high-margin regular price level $k=0$ doubles its state multiplicity and shifts noisy sampling toward profitable base levels (Supplemental Material~\cite{SupplementalMaterial}, Secs.~S3 and~S6: cell aggregates, $K=8$ breakdowns, and Holm--Bonferroni tests).

After minor embedding~\cite{cai2014minorminer} onto Pegasus $P_{16}$~\cite{boothby2020pegasus} and Zephyr $Z_{15}$~\cite{boothby2021zephyr}, the saving in physical qubits exceeds the saving in logical qubits. In the $M=12$ sweep [Fig.~\ref{fig:walsh_surjective}(c)] at $K=16$, compact binary and surjective codes need up to $7.3\times$ fewer physical qubits $N_{\mathrm{phys}}$ than DW and $12.1\times$ fewer than one-hot, and one-hot embeds in only $90\%$ of trials. Even with $25\%$ nonadditive pairwise edges beyond purely bilinear kernels, penalty-free two-spin retains a $0.96\text{--}0.98$ profit ratio and $100\%$ feasibility. Hybrid penalized codes degrade for $M \ge 48$ due to chain breaks (Supplemental Material~\cite{SupplementalMaterial}, Sec.~S3 and Fig.~S1).
\section{Analog Noise Floor, Saturation Ceilings, and Mixing Barriers}\label{sec:noisefloor}

When one-hot, domain-wall, or global penalties remain, the penalty weight is bounded from both sides. Penalties that are too weak are lost to analog noise and quantization, and penalties that are too strong slow Markov-chain mixing (Sec.~\ref{sec:spectral_barriers}).

\subsection{Noise-Floor Penalty Calibration and Saturation Ceilings}\label{sec:noisefloor_theory}

\begin{figure*}[tbp]
\centering
\subpanel{0.55\textwidth}{a}{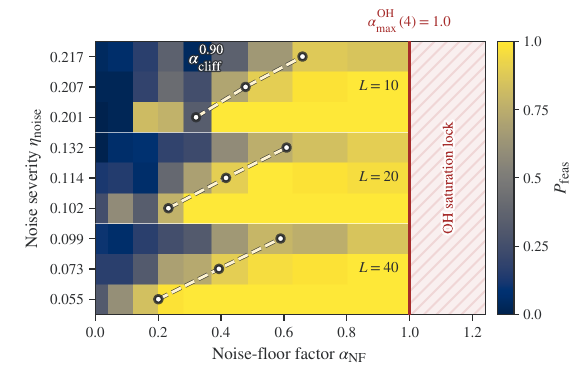}\hfill
\subpanel{0.425\textwidth}{b}{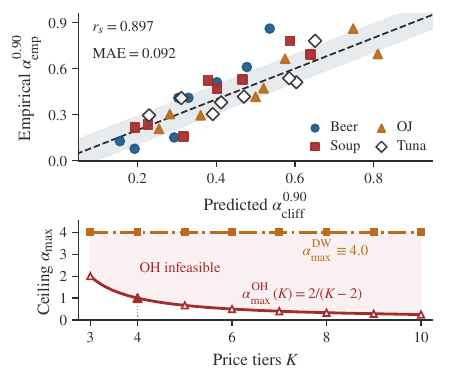}
\caption{Analog noise floor and saturation ceilings for $36$ Dominick's regimes ($M \le 12, K=4$). (a)~One-hot feasibility $P_{\mathrm{feas}}$ versus the uniform normalized penalty $\alpha_{\mathrm{NF}}$ and the composite analog noise $\eta_{\mathrm{noise}} = [\sigma_h^2 + \sigma_J^2 + (2/L)^2]^{1/2}$ at $324$ grid points, with the predicted $90\%$-feasibility threshold $\alpha_{\mathrm{cliff}}^{0.90}$ [Eq.~\eqref{eq:alpha_nf}, no fitted parameters] and the ceiling $\alpha_{\max}^{\mathrm{OH}}(4)=1.0$ [Eq.~\eqref{eq:alpha_max}]. (b)~Top: parity between the predicted $\alpha_{\mathrm{cliff}}^{0.90}$ and the empirical $90\%$ threshold $\alpha_{\mathrm{emp}}^{0.90}$ (Spearman $r_s=0.897$, mean absolute error $\mathrm{MAE}=0.092$, $n=32$); the shaded gray band denotes $\pm\mathrm{MAE} = \pm 0.092$ around $y=x$. Bottom: ceilings $\alpha_{\max}^{\mathrm{DW}}= 4.0$ versus $\alpha_{\max}^{\mathrm{OH}}(K)=2/(K-2)$.}
\label{fig:noisefloor_phase}
\end{figure*}

Retail margins of different SKUs can differ widely. Tight per-SKU minimum penalties $C_{\min,i}$ reduce the average penalty weight. However, analog Ising hardware normalizes all couplings to a single global scale $M_{\max} = \max(\max_p \abs{h_p}, \max_{p<q} \abs{J_{pq}})$ [Eq.~\eqref{eq:dr_def}] and quantizes them to $L$ levels~\cite{he2026finiteprecision} with Gaussian integrated control errors $(\sigma_h, \sigma_J)$~\cite{pearson2019analog,albash2019analog}. Let $\alpha_i = C_i/M_{\max}$ denote the normalized penalty of SKU $i$; $\alpha_{\mathrm{NF}}$ is its uniform value in the sweep of Fig.~\ref{fig:noisefloor_phase}. A low-margin SKU with $C_{\min,i} \lesssim M_{\max}/L$ loses its penalty barrier to rounding or noise. Because each SKU must be feasible, the probability that all $M$ SKUs are feasible falls multiplicatively as $M$ increases. On Dominick's Beer ($M=20, K=4, L=20, \sigma_h=0.05, \sigma_J=0.02$), bare per-SKU one-hot encoding drops to $0.0\%$ feasibility ($0.000$ vs.\ $0.660$ profit ratio with global penalties), and bare domain-wall drops to $56.7\%$ ($0.546$ vs.\ $0.922$).

Without fitting parameters to the sweep, we protect low-margin SKUs by setting $C_i^{\mathrm{NF}} = \max(1.05\,C_{\min,i},\, \alpha_{\mathrm{NF}}^* M_{\max}^{\mathrm{base}})$, where $M_{\max}^{\mathrm{base}}$ is the global scale before this calibration. A worst-case union-bound certificate appears in the Supplemental Material~\cite{SupplementalMaterial} (Sec.~S1.2). For a tighter threshold, we balance the link-erasure floor $\alpha_q^{\mathrm{erase}} = (2\kappa_J^{\mathrm{enc}} L)^{-1}$ (encoding bond-scaling factor $\kappa_J^{\mathrm{OH}}=1/2$, $\kappa_J^{\mathrm{DW}}=1/4$) against the flip-noise width $\sigma_{\mathrm{tot}} = [4(\sigma_h^2 + \bar{d}_{\mathrm{act}}\sigma_J^2) + (1 + d_{\mathrm{pen}})/(3L^2)]^{1/2}$, where $\bar{d}_{\mathrm{act}}$ and $d_{\mathrm{pen}}$ are the average active nonzero coupler degree and maximum incident penalty degree ($K-1$ one-hot; $\min(2,K-2)$ domain-wall). The violation quantile $z_P \ge 0$ satisfies $(1 - p_{\mathrm{sku}}(z_P))^M = P$ ($p_{\mathrm{sku}}$ in the Supplemental Material, Sec.~S1.2), giving
\begin{equation}\label{eq:alpha_nf}
\begin{aligned}
\alpha_{\mathrm{cliff}}^{P} &= \max\!\left(\alpha_q^{\mathrm{erase}},\, \tfrac{1}{2}\alpha_q^{\mathrm{erase}} + z_P \sigma_{\mathrm{tot}}\right), \\
\alpha_{\mathrm{NF}}^* &= \min\!\left(0.90\,\alpha_{\max}^{\mathrm{enc}},\, \alpha_{\mathrm{cliff}}^{0.95}\right).
\end{aligned}
\end{equation}

The calibration $\alpha_{\mathrm{NF}}^*$ cannot grow without limit. Once penalties exceed $M_{\max}^{\mathrm{base}}$, the penalty sets the global scale, and the normalized barrier $C_i/M_{\max}$ saturates at the inverse of the largest Ising coefficient per unit penalty weight:
\begin{equation}\label{eq:alpha_max}
\alpha_{\max}^{\mathrm{OH}}(K)=\frac{2}{K-2},\;
\alpha_{\max}^{\mathrm{DW}}(K)\equiv 4.0\;(K\ge 3),\;
\alpha_{\max}^{\mathrm{surj}}=\infty.
\end{equation}
This contrast follows from spin expansion under $b_a = (1+s_a)/2$ (Supplemental Material, Sec.~S1.2). In a one-hot clique $C_i(\sum_{k=0}^{K-1} z_{i,k}-1)^2$, the linear fields grow as $\frac{1}{2}(K-2)C_i$, so the ceiling decreases as $O(1/K)$ ($1.0$ at $K=4$, $1/3$ at $K=8$, $1/7$ at $K=16$). By contrast, a zero-indexed domain-wall chain $C_i\sum_{r=0}^{K-3}(u_{i,r+1}-u_{i,r}u_{i,r+1})$~\cite{chancellor2019domainwall,berwald2023domainwall} expands to $\frac{C_i}{4}\sum_{r=0}^{K-3}(1 + s_{i,r+1} - s_{i,r} - s_{i,r}s_{i,r+1})$; the interior linear fields cancel in pairs, leaving only boundary fields $\pm C_i/4$ and bonds $-C_i/4$, so $\alpha_{\max}^{\mathrm{DW}} \equiv 4.0$ for all $K \ge 3$. Equation~\eqref{eq:alpha_max} assumes symmetric hardware bounds ($h_{\max}=J_{\max}$, as in auxiliary-spin Ising architectures). On D-Wave architectures with $h_{\max}/J_{\max}=r_h$ ($r_h=4$ on Advantage), $\alpha_{\max}^{\mathrm{OH}}(K)=\min[2,\,2r_h/(K-2)]$ in $J$-units. The one-hot ceiling then falls below its small-$K$ value $2$ only for $K > 2+r_h$, and it still decreases as $O(1/K)$, whereas $\alpha_{\max}^{\mathrm{DW}}= 4.0$ for all $K$.

We test Eq.~\eqref{eq:alpha_nf}, without fitted parameters, in $36$ regimes per encoding on four Dominick's categories~\cite{kilts2013dominicks} ($K=4$; $M=12$ for Beer and Canned Soup, $11$ for Orange Juice, $7$ for Tuna). These regimes span $L \in \{10,20,40\}$ and $(\sigma_h,\sigma_J) \in \{(0.02,0.01),(0.05,0.02),(0.08,0.03)\}$, indexed by composite analog noise $\eta_{\mathrm{noise}} = [\sigma_h^2 + \sigma_J^2 + (2/L)^2]^{1/2}$ (Fig.~\ref{fig:noisefloor_phase}). For one-hot, Eq.~\eqref{eq:alpha_nf} ranks the empirical $90\%$ thresholds $\alpha_{\mathrm{emp}}^{0.90}$ well (Spearman $r_s = 0.897$, mean absolute error $\mathrm{MAE} = 0.092$) in the $n=32$ regimes where feasibility crosses $90\%$. The other $4$ regimes have no crossing. In $1$ regime, feasibility without calibration is already $100\%$, and $3$ high-jitter regimes never reach $90\%$ on the sweep grid. The calibration $\alpha_{\mathrm{NF}}^*$ raises one-hot feasibility from $11.3\%$ to $83.3\%$ and the profit ratio from $0.109$ to $0.702$ ($0.600$ under global penalties). The calibration falls short at high control noise ($\sigma_h=0.08$). It also falls short at coarse quantization ($L=10$), where feasibility drops to $0.0\%$ on Beer and $8.3\%$ on Canned Soup (Supplemental Material~\cite{SupplementalMaterial}, Sec.~S3). For domain-wall, Eq.~\eqref{eq:alpha_nf} does not track the threshold in the $n=10$ low-feasibility regimes ($r_s = 0.085$; the prediction exceeds it by a factor of $2.6$). There $\alpha_{\mathrm{NF}}^*$ serves only as a conservative setting below $\alpha_{\max}^{\mathrm{DW}}=4.0$; it raises domain-wall feasibility to $36/36 = 100\%$ and the profit ratio to $0.864$ ($0.835$ under global penalties).

In our ablations, post-hoc dynamic-range compression~\cite{mucke2025compression} without a noise-floor calibration did not prevent erasure at $L=20$. Roof-duality persistence reduction~\cite{boros2002pbo} leaves one-hot cliques unreduced because of their negative dual gap $-(K/2-1)C_i$. Strong domain-wall compression reduces the energy gap between feasible and infeasible states (Supplemental Material, Sec.~S3 and Fig.~S2).

\subsection{Spectral Gaps of Penalized and Slack-Bit Hamiltonians}\label{sec:spectral_barriers}

Penalties well above the noise floor slow Markov-chain mixing. At the inverse temperature $\beta_{\mathrm{obj}} = 2/\operatorname{std}(E_0|_{\mathcal{F}})$ over the feasible set $\mathcal{F}$, exact diagonalization of the symmetrized Metropolis operator $S_{\beta_{\mathrm{obj}}}$~\cite{metropolis1953equation} yields the spectral gap $\gamma_{\mathrm{Metro}} = 1 - \lambda_2(S_{\beta_{\mathrm{obj}}})$ and the mixing time $\tau_{\mathrm{mix}} \sim \gamma_{\mathrm{Metro}}^{-1}$~\cite{levin2017markov} (Supplemental Material, Sec.~S1.2). We use $\gamma_{\mathrm{Metro}}$ only as a proxy for thermal (simulated-annealing) mixing; it is not the minimum gap of a quantum annealing Hamiltonian.

\begin{figure*}[tbp]
\centering
\subpanel{0.485\textwidth}{a}{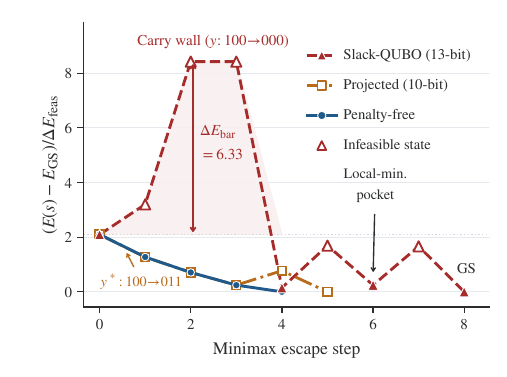}\hfill
\subpanel{0.485\textwidth}{b}{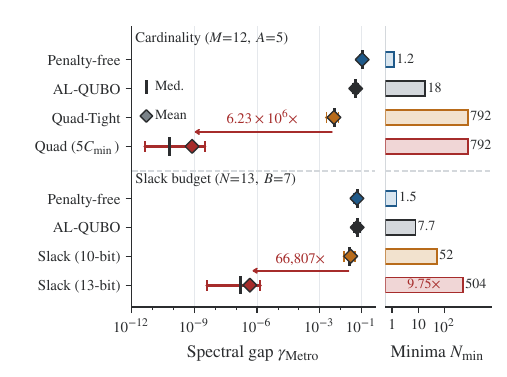}
\caption{Energy barriers and Metropolis spectral gaps. (a)~Minimax single-flip path to the ground state (GS) on an $N=13$ weighted-budget instance ($M=10$ SKUs, budget $B=7$, $3$ slack bits). Single-bit flips cannot follow the projected $10$-bit transition $y^*: 100 \to 011$, so the minimax path of the $13$-bit slack QUBO crosses a barrier at the most significant slack bit ($y: 100 \to 000$, $\Delta E_{\mathrm{bar}} = 6.33$) and passes through local minima. The projected $10$-bit and penalty-free paths do not cross this barrier. (b)~$\gamma_{\mathrm{Metro}}$ from exact diagonalization (median, min--max, mean diamond; $n=10$ instances) and mean local minima $N_{\min}$ for cardinality ($M=12, A=5$; Quad-Tight at $1.05\,C_{\min}$ vs.\ Quad at $5\,C_{\min}$, $6.23\times 10^6$-fold drop) and $3$-bit slack budget ($N=13$; $66{,}807$-fold drop, $9.75\times$ more minima).}
\label{fig:spectral_barriers}
\end{figure*}

On mixed-sign cardinality instances ($M=12, A=5, f_{\mathrm{halo}}=0.40$, $n=10$, state space $\abs{V}=4096$), quadratic penalties isolate all $\binom{12}{5}=792$ feasible states as local minima. Penalty inflation from $1.05\,C_{\min}$ (Quad-Tight) to $5\,C_{\min}$ lifts the minimax barrier by $6.7\times$ ($1.56 \to 10.54$), erases all objective couplings at $L=20$, and lowers the mean $\gamma_{\mathrm{Metro}}$ from $4.77\times 10^{-3}$ to $7.65\times 10^{-10}$, a factor of $6.23\times 10^6$ [Fig.~\ref{fig:spectral_barriers}(b)]. Replacing single-bit flips with swap moves between any two SKUs reduces the number of local minima by $660\times$ ($N_{\min}=1.2$) and raises $\gamma_{\mathrm{Metro}}$ by $22.5\times$ (medians in the Supplemental Material, Sec.~S1.2).

Linear inequalities encoded with binary slack bits (Slack-QUBO)~\cite{djidjev2023inequality} add a further barrier. On tight budgets ($M=10$, $\sum_i w_i x_i \le 7$, $w_i \in \{1,2\}$, three slack bits $[1,2,4]$, $N=13, \abs{V}=8192$, $n=10$ instances), comparing the $13$-bit slack Hamiltonian against its exact $10$-bit projection $\min_y H(x,y)$ isolates carry-bit trapping. A single decision flip that requires a multi-bit slack carry ($011 \leftrightarrow 100$) forces the $13$-bit Markov chain through infeasible high-energy states [Fig.~\ref{fig:spectral_barriers}(a)]. These carry barriers increase the number of local minima by $9.75\times$ ($52 \to 504$), raise $\DR_{\mathrm{sig}}$ to $448.7$, and reduce the mean $\gamma_{\mathrm{Metro}}$ by a factor of $66{,}807$ ($3.01\times 10^{-2} \to 4.50\times 10^{-7}$; medians in the Supplemental Material, Sec.~S1.2).

Fixed unbalanced penalties (Unbal-QUBO)~\cite{montanez2024unbalanced} bypass slack bits on tight budgets yet distort loose budgets, dropping ground-state accuracy to $10\%$ versus $90\%$ for adaptive augmented-Lagrangian QUBO (AL-QUBO)~\cite{cellini2024qalbp} (Supplemental Material, Sec.~S3). Global quadratic penalties and monolithic augmented-Lagrangian penalties both add dense cliques. Section~\ref{sec:admm} removes these cliques by a sparse two-block decomposition.
\section{Sparse Two-Block ADMM, Minor Embedding, and Chain-Break Decoding}\label{sec:admm}

Surjective codes remove the penalty within each SKU. Retail promotions still impose $m$ global linear inequalities $\bm{A}\bm{x}\le\bm{b}$ on budgets, display slots, and category quotas. Quadratic encodings of these constraints (AL-QUBO~\cite{cellini2024qalbp}, Unbal-QUBO~\cite{montanez2024unbalanced}, and Slack-QUBO~\cite{djidjev2023inequality}) turn the sparse cross-elasticity graph into a complete graph on $M$ vertices. On annealers with limited connectivity, such cliques exhaust minor-embedding resources, inflate dynamic range, and cause chain breaks~\cite{lozano2026penaltyfree,jeong2025embedding} [Fig.~\ref{fig:pegasus_embedding}(a)].

\subsection{Sparse Two-Block ADMM Decomposition}

For binary promotion decisions ($K=2$), we minimize $E_0(\bm{x}) = \bm{c}_0^\top\bm{x} + \bm{x}^\top W_0 \bm{x}$ over $\bm{x}\in\{0,1\}^M$. Here, strictly upper-triangular $W_0$ encodes sparse cross-elasticities. Operator splitting separates $\bm{x}$ from a continuous relaxation copy $\bm{z}\in\mathcal{C}:=\{\bm{z}\in[0,1]^M : \bm{A}\bm{z}\le\bm{b}\}$ (distinct from the one-hot vector in Eq.~\eqref{eq:retail_obj}), eliminating constraint cliques. Three-block ADMM~\cite{gambella2020admm} adds a smoothing block $\bm{y}\in\mathbb{R}^M$ (weight $\eta>0$) to the consensus penalty $\rho>0$; eliminating $\bm{y}_k$ through $\bm{\lambda}_k = \eta\bm{y}_k$ leaves the binary linear field $q_i^{(k)} = c_{0,i} + (1 - \rho/\eta)\lambda_{k-1,i} + \frac{\rho}{2}(1 - 2z_{k-1,i})$ in the binary $\bm{x}$-subproblem (Block~1). For $\rho > \eta$, the dual prefactor $(1-\rho/\eta)$ is negative, and the dual term pushes $\bm{x}$ away from the constraint set. For $\rho > 2(\eta\delta_\infty + L_0)$, infeasible binary states become fixed points of the iteration (Supplemental Material~\cite{SupplementalMaterial}, Sec.~S1.3).

The two-block limit $\eta\to\infty$ ($\bm{y}\equiv\bm{0}$)~\cite{boyd2011admm} restores the $+1$ dual prefactor, and the fixed-point condition above no longer applies. Because $x_i^2 = x_i$ on $\{0,1\}^M$, the consensus term $\frac{\rho}{2}\norm{\bm{x}-\bm{z}}_2^2$ is diagonal, giving $\bm{x}_k = \arg\min_{\bm{x}\in\{0,1\}^M}\bm{x}^\top Q_{\mathrm{sub}}^{(k)}\bm{x}$ with
\begin{align}
Q_{\mathrm{sub}}^{(k)} &= W_0 + \diag\!\Bigl(\bm{c}_0 + \bm{\lambda}_{k-1} + \frac{\rho_k}{2}(\bm{1}-2\bm{z}_{k-1})\Bigr), \nonumber\\
\bm{z}_k &= \Pi_{\mathcal{C}}\!\Bigl(\bm{x}_k + \frac{\bm{\lambda}_{k-1}}{\rho_k}\Bigr), \nonumber\\
\bm{\lambda}_k &= \bm{\lambda}_{k-1} + \rho_k(\bm{x}_k - \bm{z}_k).
\label{eq:admm_2block}
\end{align}
Writing $W_{\mathrm{sub}}^{(k)}$ for the strictly upper-triangular off-diagonal part of $Q_{\mathrm{sub}}^{(k)}$, Eq.~\eqref{eq:admm_2block} gives $W_{\mathrm{sub}}^{(k)}= W_0$ at every step, so the subproblem needs no slack qubits and no added edges. We warm-start $(\bm{z}_0,\bm{\lambda}_0)$ from the McCormick bilinear-envelope LP relaxation ($\bm{z}_0=\bm{x}_{\mathrm{LP}}$, $\bm{\lambda}_0=\bm{A}^\top\bm{\mu}_{\mathrm{LP}}$; mean $24.5\text{ ms}$, deducted from the budget) and evaluate the Euclidean projection $\Pi_{\mathcal{C}}$ onto the polytope by solving its $m$-dimensional dual quadratic program (below $1\text{ ms}$).

\subsection{Equal-Wall-Clock \texorpdfstring{$L=20$}{L=20} Performance and Classical Boundaries}

\begin{table*}[tbp]
\centering
\caption{Constrained pricing benchmark at equal wall-clock time ($t=2.0\text{ s}$, single-threaded CPU, preprocessing deducted, no post-repair; $n=100$ instances, $M \in \{40,\dots,120\}$, $m \in \{5,8\}$, $L=20$ analog noise). Optimality gaps (\%) are mean $\pm$ std over feasible samples ($\mathrm{gap}_{\mathrm{feas}}$) and over all samples with infeasible samples scored as $100\%$ ($\mathrm{gap}_{\mathrm{pen100}}$). The CPU controls (bottom block, $C_p=0$) use unquantized double-precision couplings without Ising dynamic-range scaling. Extended $5.0\text{ s}$, noiseless, and chain-break benchmarks are given in Table~S3 of the Supplemental Material~\cite{SupplementalMaterial}.}
\label{tab:admm_main}
\footnotesize
\setlength{\tabcolsep}{6.0pt}
\begin{tabular}{@{}lccccc@{}}
\toprule
Method & Edges & $\DR_{\mathrm{sig}}$ & Feas. & $\mathrm{gap}_{\mathrm{feas}}$ (\%) & $\mathrm{gap}_{\mathrm{pen100}}$ (\%) \\
\midrule
Two-block ADMM & 716 & 43.8 & $100.0\%$ & $3.88 \pm 2.94$ & $3.88 \pm 2.94$ \\
AL-QUBO & 3,560 & 722.1 & $100.0\%$ & $48.57 \pm 23.32$ & $48.57 \pm 23.32$ \\
Unbal-QUBO & 3,560 & 674.9 & $60.0\%$ & $37.12 \pm 12.37$ & $62.27 \pm 32.26$ \\
Slack-QUBO & 5,644 & $2.67\times 10^{6}$ & $69.0\%$ & $63.62 \pm 8.91$ & $74.90 \pm 18.38$ \\
\midrule
\multicolumn{6}{@{}l}{\textit{Unquantized double-precision CPU controls ($C_p=0$)}} \\
Swap-SA (CPU) & 716 & --- & $100.0\%$ & $0.48 \pm 0.62$ & $0.48 \pm 0.62$ \\
Tabu (CPU) & 716 & --- & $100.0\%$ & $0.07 \pm 0.32$ & $0.07 \pm 0.32$ \\
\bottomrule
\end{tabular}
\end{table*}

\begin{figure*}[tbp]
\centering
\subpanel{0.485\textwidth}{a}{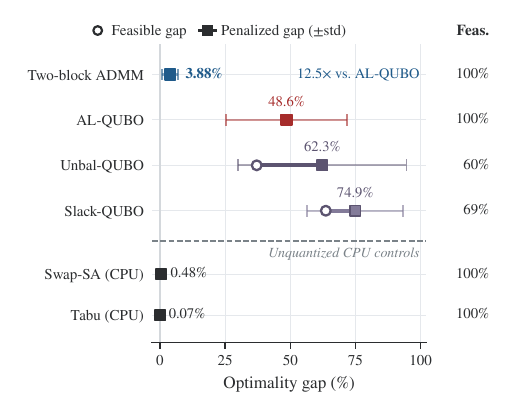}\hfill
\subpanel{0.485\textwidth}{b}{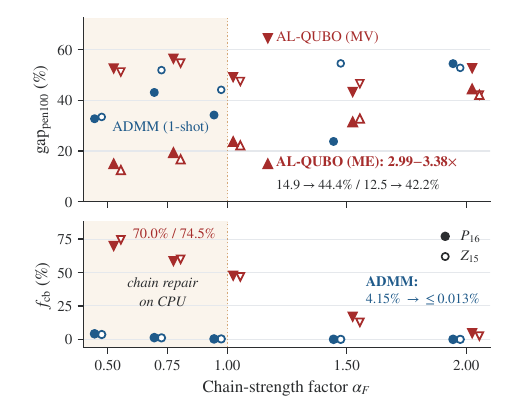}
\caption{Equal-wall-clock ADMM benchmark and chain-break decoding artifact. (a)~Benchmark at $t=2.0\text{ s}$ with $L=20$ noise ($n=100$, $M\in\{40,\dots,120\}$, $m\in\{5,8\}$): $\mathrm{gap}_{\mathrm{pen100}}$ (squares), $\mathrm{gap}_{\mathrm{feas}}$ (circles), feasibility, and CPU controls. (b)~Chain-break decoding artifact on $P_{16}$ (filled markers) and $Z_{15}$ (open markers) ($M=60, m=5, n=10, L=20$): $\mathrm{gap}_{\mathrm{pen100}}$ versus the relative ferromagnetic chain coupling $\alpha_F$ for unbiased majority-vote (MV) decoding of ADMM (circles) and for MV (down-triangles) and energy-minimizing (ME, up-triangles) decoding of AL-QUBO, with the chain-break fraction $f_{\mathrm{cb}}$. At $\alpha_F=0.50$, $70.0\text{--}74.5\%$ of AL-QUBO chains break; at $\alpha_F=2.0$, the ME gap is $2.99\text{--}3.38\times$ larger. The shaded region marks weak chain coupling, $\alpha_F\le 1$. In (b), markers are offset horizontally for visibility.}
\label{fig:admm_chainbreak}
\end{figure*}

We compare two-block ADMM with AL-QUBO, Unbal-QUBO, and Slack-QUBO in a single-threaded benchmark at $t=2.0\text{ s}$ ($n=100$, $M\in\{40,\dots,120\}$, $m\in\{5,8\}$). Preprocessing time is deducted from the budget, no post-repair is applied, all methods use the same simulated annealing solver, and the noise model is $L=20$ with $\sigma_h=0.05$ and $\sigma_J=0.02$. Table~\ref{tab:admm_main} and Fig.~\ref{fig:admm_chainbreak}(a) show feasibility, feasible gap ($\mathrm{gap}_{\mathrm{feas}}$), and penalized gap ($\mathrm{gap}_{\mathrm{pen100}}$, infeasible $=100\%$). Two-block ADMM keeps $716$ edges and $\DR_{\mathrm{sig}}=43.8$ ($\varepsilon_{\mathrm{erase}}=51.0\%$). It reaches $100\%$ feasibility with a mean $\mathrm{gap}_{\mathrm{pen100}}$ of $3.88\%$. Dense AL-QUBO ($3{,}560$ edges, $\DR_{\mathrm{sig}}=722.1$, $100\%$ erasure) reaches $48.6\%$, more than $12\times$ larger. Unbal-QUBO ($60\%$ feasibility, $62.3\%$ gap) and Slack-QUBO ($69\%$ feasibility, $74.9\%$ gap, $34.9$ mean slack qubits) have larger gaps still. The same ordering holds at $t=5.0\text{ s}$ ($4.02\%$ vs.\ $62.7\%$; Supplemental Material~\cite{SupplementalMaterial}, Table~S3).

These gains have two limits. On a single CPU core, penalty-free Tabu search ($0.07\%$ mean gap) and Swap-SA ($0.48\%$) reach smaller gaps. This is consistent with matched-budget benchmarks showing that quantum subproblem solvers do not improve ADMM outcomes over classical ones~\cite{hossain2026admm}. Two-block ADMM is therefore useful as a sparse compiler for noisy Ising hardware, not as a standalone CPU solver. On a QPU, each ADMM iteration also adds reprogramming latency. In a separate $2.0\text{ s}$ noiseless control ($n=30$, $m=5$; Supplemental Material~\cite{SupplementalMaterial}, Table~S3), noiseless ADMM does not differ significantly from noisy ADMM ($p_{\mathrm{H}}=0.144$); $2/30$ noiseless runs end in infeasible cycles. Over feasible runs only, the mean gaps are $5.65\%$ (noiseless) and $4.37\%$ (noisy).

\begin{figure*}[t]
\centering
\subpanel{0.56\textwidth}{a}{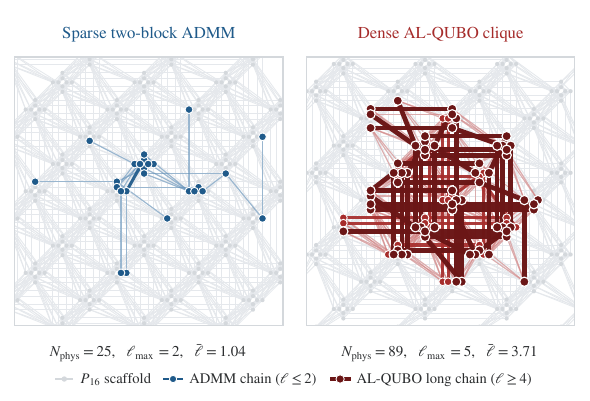}\hfill
\subpanel{0.415\textwidth}{b}{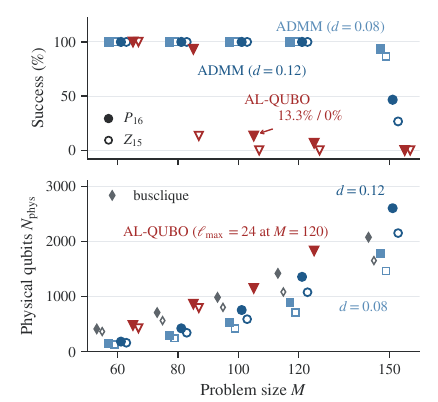}
\caption{Minor-embedding topologies and scaling on Pegasus $P_{16}$ and Zephyr $Z_{15}$. (a)~Pegasus $P_{16}$ minor embeddings ($M=24, m=5$, edge density $d=0.12$): sparse two-block ADMM gives short chains and dense AL-QUBO gives long chains (mean chain length $\bar{\ell}$ printed in each panel). (b)~Heuristic \texttt{minorminer} embedding success and $N_{\mathrm{phys}}$ for $M\in\{60,\dots,150\}$ on $P_{16}$ and $Z_{15}$ (filled markers $P_{16}$, open markers $Z_{15}$) for sparse ADMM with $d=0.08$ (squares) and $d=0.12$ (circles) and for AL-QUBO (triangles), with the deterministic clique embedding (\texttt{busclique}, diamonds) as reference ($M=60, P_{16}, d=0.12$: $\ell_{\max}=5.8$ ADMM vs.\ $11.8$ AL-QUBO). The in-panel label $\ell_{\max}=24$ is the AL-QUBO value on $P_{16}$ at $M=120$, its largest successfully embedded size. Markers are offset horizontally for visibility.}
\label{fig:pegasus_embedding}
\end{figure*}

\subsection{Embedding Success and Chain-Break Decoding}

Tests on Pegasus $P_{16}$~\cite{boothby2020pegasus} and Zephyr $Z_{15}$~\cite{boothby2021zephyr} cover $M\in\{60,\dots,150\}$ at graph densities $d\in\{0.08,0.12\}$ [Fig.~\ref{fig:pegasus_embedding}(b)]. Across $15$ \texttt{minorminer}~\cite{cai2014minorminer} trials ($15\text{ s}$ timeout), the sparse ADMM subproblem graphs embed in $100\%$ of trials through $M=120$ on both chips ($93.3\%$ on $P_{16}$, $86.7\%$ on $Z_{15}$ at $M=150, d=0.08$). Dense AL-QUBO cliques drop to $0.0\text{--}13.3\%$ success for $M\in\{100,120\}$ and fail at $M=150$. Compared with deterministic \texttt{busclique} clique embedding~\cite{boothby2016busclique}, sparse ADMM cuts $N_{\mathrm{phys}}$ by $1.52\text{--}3.00\times$ ($d=0.08$) and $1.00\text{--}2.30\times$ ($d=0.12$) up to $M=120$ before \texttt{busclique} crosses over at $M=150, d=0.12$ ($2{,}074$ vs.\ $2{,}602$ on $P_{16}$ and $1{,}650$ vs.\ $2{,}150$ on $Z_{15}$). Under $L=20$ noise on $P_{16}$, shorter chains at $\alpha_F=1.5$~\cite{choi2008embedding} and $d=0.08$ cut chain breaks from $26.3\text{--}50.9\%$ in AL-QUBO ($63.7\%$ at $\alpha_F=1.0, M=100$) to $0.00\text{--}0.23\%$ in ADMM ($\le 1.84\%$ across all six regimes). Majority voting is undefined when an even-length chain has equal numbers of up and down spins, so we break such ties at random. Ties occurred $19{,}415$ times for AL-QUBO and $230$ times for ADMM.

Chain-break post-processing can hide this failure. On constrained $M=60, m=5$ instances ($n=10$, $L=20$; Fig.~\ref{fig:admm_chainbreak}(b)), we compare unbiased majority-vote (MV) decoding with energy-minimizing chain-break resolution (ME). ME keeps intact chains fixed and greedily assigns broken chains to minimize the unquantized logical energy (implemented as \texttt{minimize\_energy} in D-Wave Ocean). When chain coupling is weak ($\alpha_F=0.50$), ME reduces $\mathrm{gap}_{\mathrm{pen100}}$ for AL-QUBO from $52.6\%$ to $14.9\%$ ($P_{16}$) and from $51.2\%$ to $12.5\%$ ($Z_{15}$). This improvement is an artifact of the decoder. With $\alpha_F=0.50$, $70.0\%$ ($P_{16}$) and $74.5\%$ ($Z_{15}$) of AL-QUBO chains break, so most of the optimization is done by the double-precision host CPU (cf.\ Ref.~\cite{lozano2026penaltyfree}). When chains stay intact at $\alpha_F = 2.0$ ($f_{\mathrm{cb}}=4.65\%$ on $P_{16}$, $2.49\%$ on $Z_{15}$), the AL-QUBO (ME) gap rises by $2.99\times$ ($P_{16}$) and $3.38\times$ ($Z_{15}$) to $44.4\%$ and $42.2\%$, because quantization erases $100\%$ of its objective couplings. Single-iteration sparse ADMM ($167$ and $139$ physical qubits vs.\ $452$ and $368$ for AL-QUBO) holds $f_{\mathrm{cb}}\le 0.013\%$ at $\alpha_F=2.0$ ($0.0125\%$ on $P_{16}$, $0.00\%$ on $Z_{15}$; $7.4\%$ erasure). The multi-iteration ADMM runs ($t\ge 2.0\text{ s}$) used logical graphs. A single embedded ADMM iteration at $\alpha_F=2.0$ reaches only $50\%$ feasibility on $P_{16}$ and $Z_{15}$ ($\mathrm{gap}_{\mathrm{pen100}}=52.9\text{--}54.5\%$). An embedded implementation therefore needs several iterations, and on a QPU each dual update adds $\sim 10\text{--}20\text{ ms}$ of programming latency. The same decoding artifact occurs on multilevel Dominick's instances (Supplemental Material~\cite{SupplementalMaterial}, Sec.~S4).
\section{Gate-Model QAOA Compilation and Hardware Noise}\label{sec:qaoa}

Penalty overhead and sparse connectivity also limit gate-model variational circuits. There, two-qubit gate error $p_{2q}$, SWAP routing, and measurement error $p_{\mathrm{ro}}$ take the role that coupling quantization plays on annealers.

\subsection{Domain-Wall Mixer and Penalty-Dominated Gradients}\label{sec:qaoa_dwxy}

For zero-indexed DW registers $(u_0,\dots,u_{K-2})$ we use the gate-model convention $u_r = (1-Z_r)/2$ ($0\leftrightarrow +1$). In this convention, the feasible subspace $\mathcal{S}_{\mathrm{DW}}$ is spanned by the $K$ monotonic bitstrings $\lvert k\rangle_{\mathrm{DW}} = \lvert 1^k 0^{K-1-k}\rangle$ ($0\le k\le K-1$)~\cite{chancellor2019domainwall,berwald2023domainwall}. The standard Hamming-weight-preserving $XY$ couplings $\tfrac{1}{2}(X_r X_{r+1} + Y_r Y_{r+1})$~\cite{hadfield2019qaoa,wang2020xymixers} break monotonicity: they map $\lvert 100\rangle \mapsto \lvert 010\rangle \notin \mathcal{S}_{\mathrm{DW}}$. A single naive $XY$ layer lowers feasibility to $P_{\mathrm{feas}}=0.181$ at $\beta=1.2$ ($M=3, K=4$).

\begin{figure*}[tbp]
\centering
\subpanel{0.44\textwidth}{a}{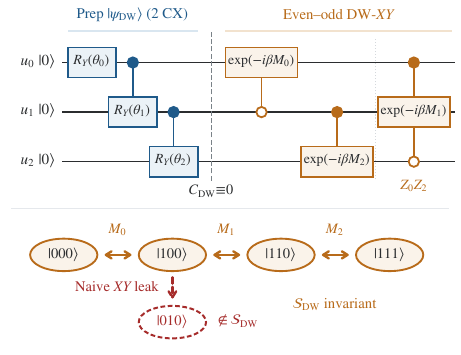}\hfill
\subpanel{0.26\textwidth}{b}{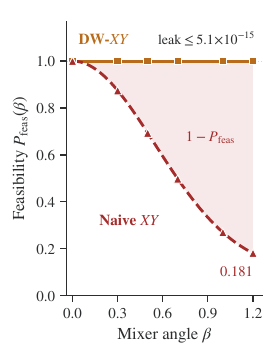}\hfill
\subpanel{0.27\textwidth}{c}{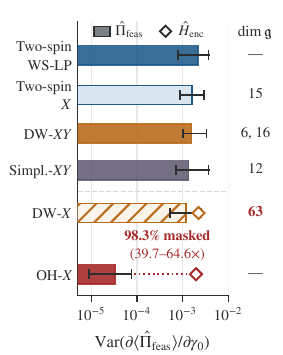}
\caption{Domain-wall mixer, invariance of the feasible subspace, and penalty-dominated gradients ($M=3, K=4$). (a)~Three-qubit state-preparation and even--odd DW-$XY$ circuit [Eq.~\eqref{eq:dw_xy_mixer}] with closed four-state path $\mathcal{S}_{\mathrm{DW}}$ vs.\ naive-$XY$ leakage $\lvert 100\rangle\mapsto\lvert 010\rangle$. (b)~Single-layer $P_{\mathrm{feas}}(\beta)$: DW-$XY$ keeps leakage $\le 5.1\times 10^{-15}$ while naive $XY$ drops to $0.181$. (c)~Feasible-profit gradient variance $\Var(\partial_{\gamma_0}\langle\widehat{\Pi}_{\mathrm{feas}}\rangle)$ at $p=6$ (bars: mean; whiskers: min--max, $n=15$) and single-SKU dynamical Lie algebra (DLA) dimension $\dim\mathfrak{g}$. In OH-$X$, the penalty term accounts for $98.3\%$ of the gradient variance on $\partial_{\gamma_0}$ ($97.4\%$ over all angles); DW-$XY$, Simplotope-$XY$, and Two-spin WS-LP are shown for comparison. Dashes indicate no distinct single-SKU DLA reduction.}
\label{fig:dwxy_circuit}
\end{figure*}

To remove the quadratic penalty ($C_{\mathrm{DW}}= 0$), we implement the adjacent-tier transition $k\leftrightarrow k+1$ onto each SKU chain using virtual boundary spins $Z_{-1}\equiv -I$ and $Z_{K-1}\equiv +I$~\cite{chancellor2019domainwall,berwald2023domainwall}:
\begin{equation}\label{eq:dw_xy_mixer}
M_r^{\mathrm{DW\text{-}XY}} = \frac{1}{2}\!\left(I - Z_{r-1} Z_{r+1}\right) X_r \qquad (0 \le r \le K-2).
\end{equation}
The pattern $(u_{r-1}, u_{r+1})=(0,1)$ never occurs in $\mathcal{S}_{\mathrm{DW}}$. On $\mathcal{S}_{\mathrm{DW}}$, the factor $\tfrac{1}{2}(I-Z_{r-1}Z_{r+1})$ therefore acts as the projector $\lvert 1\rangle\langle 1\rvert_{r-1}\otimes\lvert 0\rangle\langle 0\rvert_{r+1}$. An even--odd Trotterized layer $U_M^{\mathrm{DW\text{-}XY}}(\beta)$ built from Eq.~\eqref{eq:dw_xy_mixer} leaves $\mathcal{S}_{\mathrm{DW}}$ invariant for all $\beta$ [Fig.~\ref{fig:dwxy_circuit}(a)]. In statevector simulations at $M=3, K=4$, the leakage $1-P_{\mathrm{feas}}$ stays below $5.1\times 10^{-15}$, that is, at machine precision, for all $\beta\in[0,1.2]$ [Fig.~\ref{fig:dwxy_circuit}(b)].

Each DW-$XY$ layer requires $(4K-8)M$ CNOTs. Preparing the uniform feasible state $\lvert \psi_{\mathrm{DW}}\rangle^{\otimes M}$ takes $(K-2)M$ CNOTs. At $K=4$ this is $60\%$ fewer than for the one-hot Simplotope-$XY$ ansatz, and the saving scales as $1-(K-2)/(2K-3)$. On one SKU these generators span $\mathfrak{so}(K)$. Together with the diagonal $Z$ fields they generate a dynamical Lie algebra (DLA) of dimension $K^2$, which corresponds to the path-$XY$ case of the classification in Ref.~\cite{kordonowy2026liealgebra}. At $K=4$ this gives $\dim\mathfrak{g}=6$ for $\mathfrak{so}(4)$ and $16$ with $Z$ fields, compared with $63$ for the penalized DW-$X$ ansatz. The Lie-algebra derivation and the single-CNOT synthesis of the controlled-$R_Y$ gate are given in the Supplemental Material~\cite{SupplementalMaterial} (Sec.~S1.4).

In penalized one-hot circuits, the penalty dominates the gradient. At QAOA depth $p=6$ on bilinear $M=3, K=4$ instances ($n=15$), the penalty accounts for $97.4\%$ of the OH-$X$ gradient variance of the encoded energy over all angles ($2.37\times 10^{-2}$, versus $6.28\times 10^{-4}$ for the feasible profit). The feasible-profit phase gradient variance $\Var(\partial_{\gamma_0}\langle\widehat{\Pi}_{\mathrm{feas}}\rangle)$ drops to $3.33\times 10^{-5}$, or $39.7\text{--}64.6\times$ below penalty-free DW-$XY$, Simplotope-$XY$, and two-spin ans\"atze [Fig.~\ref{fig:dwxy_circuit}(c)]. Under depolarizing noise ($p=2$, $p_{2q}=5\times 10^{-3}$), DW-$XY$ exceeds Simplotope-$XY$ in unconditional approximation ratio ($\mathrm{uAR}=0.496$ vs.\ $0.368$) and feasibility ($0.708$ vs.\ $0.558$). Both remain below penalty-free LP-warm-started two-spin QAOA (Two-spin WS-LP; $\mathrm{uAR}=0.884$, $P_{\mathrm{feas}}=1.000$).

\subsection{Heavy-Hex Routing, Readout Error, and Zero-Noise Extrapolation}\label{sec:qaoa_heavyhex}

\begin{figure*}[tbp]
\centering
\subpanel{0.322\textwidth}{a}{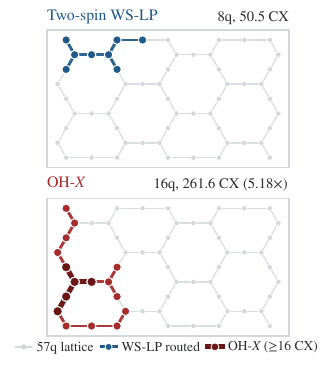}\hfill
\subpanel{0.322\textwidth}{b}{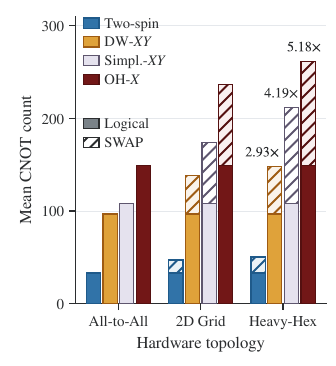}\hfill
\subpanel{0.322\textwidth}{c}{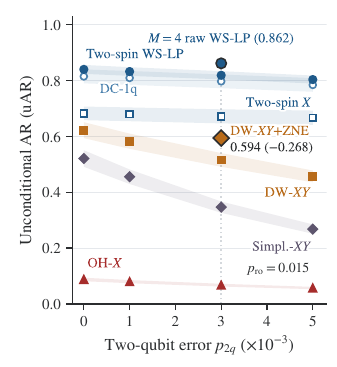}
\caption{Compilation on three topologies, IBM Heavy-Hex routing, and dependence on gate noise. (a)~Representative $M=4, K=4, p=1$ layouts on $57$-qubit Heavy-Hex ($52$ vs.\ $242$ CX), contrasting $8$-qubit Two-spin WS-LP with $16$-qubit OH-$X$ (means $50.5$ vs.\ $261.6$ CX, $n=12$). (b)~Logical (solid) and SWAP (hatched) CNOT counts on All-to-All, 2D Grid, and Heavy-Hex ($n=12$). (c)~Routed Heavy-Hex $\mathrm{uAR}$ vs.\ $p_{2q}$ at $p_{\mathrm{ro}}=0.015$ for $M=3$ (markers: mean over $n=12$ instances, a separate ensemble from the $n=30$ ensemble of the text and Table~S4, Panel~A; bands: $\pm$ standard error of the mean; includes Two-spin $X$ and DC-1q, Sec.~\ref{sec:qaoa_fraclp}). The two large markers at $p_{2q}=3\times 10^{-3}$ are $M=4$ results: DW-$XY$+ZNE ($0.594$) and unmitigated Two-spin WS-LP ($0.862$).}
\label{fig:heavyhex_routing}
\end{figure*}

We compile six QAOA ans\"atze (Two-spin WS-LP, the single-qubit digitized counterdiabatic variant Two-spin DC-1q of Sec.~\ref{sec:qaoa_fraclp}, Two-spin $X$ with the standard mixer, DW-$XY$, Simplotope-$XY$, and OH-$X$) onto all-to-all connectivity, a $6\times 6$ grid, and a $57$-qubit IBM heavy-hex coupling map~\cite{chamberland2020heavyhex}. Compilation uses \texttt{Qiskit} at its highest optimization level with SABRE heuristic routing~\cite{li2019sabre} and the basis $\{\mathrm{CX}, R_Z, \sqrt{X}, X\}$ (full $M=3,4$ tables in the Supplemental Material~\cite{SupplementalMaterial}, Table~S4). The $M=3$ ($d=1.0$) and $M=4$ ($d=0.50$) suites are unconstrained ($m=0$) and have different graph densities. The routed depolarizing model neglects single-qubit and idle $T_1/T_2$ errors. At $M=3$, the $p=0$ classical LP state alone reaches $\mathrm{uAR}=0.650$. Sparse qubit connectivity increases the gate overhead of each encoding. At $M=4, K=4$ ($p=1, n=12$), Two-spin WS-LP uses $8$ qubits with zero preparation or mixer CNOTs and compiles to $50.5$ Heavy-Hex CNOTs ($+17.2$ SWAP CNOTs, $d_{2q}=35.8$). This is $2.93\times$ fewer two-qubit gates than DW-$XY$ ($148.1$), $4.19\times$ fewer than Simplotope-$XY$ ($211.8$), and $5.18\times$ fewer than OH-$X$ ($261.6$) [Figs.~\ref{fig:heavyhex_routing}(a) and~\ref{fig:heavyhex_routing}(b)]. Under per-gate depolarizing noise on routed Heavy-Hex circuits ($M=3, K=4, n=30, p_{2q}=2\times 10^{-3}$, Table~S4, Panel~A), Two-spin WS-LP reaches $\mathrm{uAR}=0.851$ ($P_{\mathrm{feas}}=1.000$), compared with $0.587$ for DW-$XY$ ($P_{\mathrm{feas}}=0.894$), $0.478$ for Simplotope-$XY$, and $0.080$ for OH-$X$ ($P_{\mathrm{feas}}=0.154$). Without a warm start, Two-spin $X$ reaches $\mathrm{uAR}=0.684$ in the same ensemble. Part of the advantage of Two-spin WS-LP therefore comes from the LP warm start, whose $p=0$ state alone gives $0.650$.

Readout error affects constrained encodings more than penalty-free ones. On Heavy-Hex at $M=4$ and $p_{2q}=3\times 10^{-3}$, symmetric measurement error ($p_{\mathrm{ro}}=0.015$) reduces Two-spin WS-LP by only $\Delta\mathrm{uAR}=-0.0149$ ($0.877\to 0.862$, $P_{\mathrm{feas}}\equiv 1.000$), whereas DW-$XY$ drops by $-0.0457$, $3.1\times$ more, ($0.561\to 0.515$, $P_{\mathrm{feas}}: 0.826\to 0.763$). Every two-spin bitstring decodes to a valid price vector, whereas a single-bit readout flip can take a DW bitstring out of $\mathcal{S}_{\mathrm{DW}}$. Real superconducting qubits relax asymmetrically ($\lvert 1\rangle\to\lvert 0\rangle$), and we apply no readout error mitigation. We did not simulate either effect. Neither removes the mechanism above.

Local unitary folding ($\mathrm{CX}\to\mathrm{CX}^3$) with \mbox{$1{\times}/3{\times}$} Richardson ZNE, $\hat{O}_{\mathrm{ZNE}} = \tfrac{3}{2}O_1 - \tfrac{1}{2}O_3$~\cite{temme2017zne,giurgicatiron2020zne}, is limited by shot noise and by readout error. A fixed shot budget $N_{\mathrm{shots}}$ split evenly between scale factors $\lambda=1$ and $\lambda=3$ inflates estimator variance as $\Var(\hat{O}_{\mathrm{ZNE}})=(9\sigma_1^2+\sigma_3^2)/(2N_{\mathrm{shots}})$, roughly $5\times$ above unmitigated sampling. At $p_{2q}=10^{-3}$ and $p_{\mathrm{ro}}=0$, ZNE therefore raises the root-mean-square error (RMSE) of Two-spin WS-LP at $N_{\mathrm{shots}}=1024$ ($0.0086\to 0.0109$) and breaks even only at $N_{\mathrm{shots}}=4096$ (shot-budget sweep in the Supplemental Material~\cite{SupplementalMaterial}, Fig.~S3). Gate folding does not act on measurement errors. At $M=4$, $p_{2q}=3\times 10^{-3}$, and $p_{\mathrm{ro}}=0.015$, mitigated DW-$XY$+ZNE reaches only $\mathrm{uAR}=0.594$, $0.268$ below unmitigated Two-spin WS-LP ($0.862$) [Fig.~\ref{fig:heavyhex_routing}(c)]. In this setting, $1\times/3\times$ Richardson ZNE without readout mitigation does not close the gap to the penalty-free encoding.

\subsection{Fractional LP Relaxations and Counterdiabatic Terms}\label{sec:qaoa_fraclp}

When the LP relaxation is integral, or when the state space is small enough for sampling to find the optimum, warm-started QAOA~\cite{egger2021warmstart} can reproduce classical rounding. On nonadditive Potts-type ($P_{kl}=\delta_{kl}$) instances at $M=4, K=4$, we exclude both effects. In all $n=15$ constrained instances (each with $256$ states and $m=3$ linear constraints), no component of the LP solution is integral, either in the tier indicators or in the two-spin bits. Uniform sampling reaches a $64$-shot ground-state hit rate of only $\mathrm{hit}_{64}=22.2\%$. Full metrics for $M=3,4$ appear in the Supplemental Material~\cite{SupplementalMaterial} (Table~S4).

\begin{figure}[tbp]
\centering
\subpanel{\linewidth}{a}{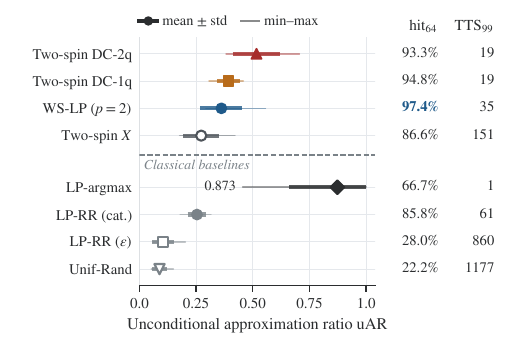}\\[4pt]
\subpanel{\linewidth}{b}{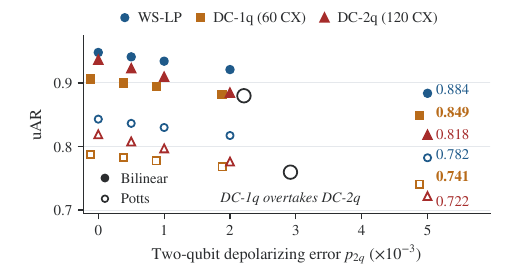}
\caption{Fractional-LP stress test and counterdiabatic noise crossover. (a)~Noiseless statevector benchmark ($M=4, K=4, p=2$, $256$ states, $0\%$ LP integrality, $n=15$): $\mathrm{uAR}$ (mean $\pm$ std, min--max), $64$-shot hit rate $\mathrm{hit}_{64}$, and median shots-to-solution $\mathrm{TTS}_{99}$ for WS-LP, DC-1q/DC-2q, uniform sampling (Unif-Rand), categorical/clipped LP rounding [LP-RR (cat.)/$(\varepsilon)$], and LP-argmax. (b)~Mean $\mathrm{uAR}$ ($n=15$) vs.\ $p_{2q}$ at $M=3, K=4, p=2$ for WS-LP, DC-1q ($60$ CX), and DC-2q ($120$ CX); filled markers: bilinear suite, open markers: Potts suite. DC-1q overtakes DC-2q for $p_{2q}$ above $2.2\text{--}2.9\times 10^{-3}$; the large open circles mark these crossover points, estimated by linear interpolation between the simulated points at $p_{2q}=2\times 10^{-3}$ and $5\times 10^{-3}$. In (b), DC-1q markers are offset horizontally for visibility.}
\label{fig:fractional_lp_dc}
\end{figure}

In noiseless statevector simulations at $p=2$ [Fig.~\ref{fig:fractional_lp_dc}(a)], Two-spin WS-LP ($112$ CX, regularization $\varepsilon=0.25$) outperforms categorical randomized LP rounding [LP-RR (cat.)] on all metrics. It raises $\mathrm{uAR}$ from $0.254$ to $0.362$, lifts $P_{\mathrm{gs}}$ from $0.058$ to $0.107$, moves $\mathrm{hit}_{64}$ from $85.8\%$ to $97.4\%$, and lowers median $\mathrm{TTS}_{99}$ from $61$ to $35$. With angles optimized per instance on the exact statevector, WS-LP therefore samples optimal solutions more often than stochastic LP rounding. In single-shot quality, WS-LP is below deterministic per-SKU rounding (LP-argmax; $0$ CX, $\mathrm{uAR}=0.873$, $P_{\mathrm{gs}}=0.667$), and exact classical MILP (\texttt{HiGHS}~\cite{huangfu2018highs}) solves each $M=4$ instance in $15\text{ ms}$ on average. Both classical baselines therefore remain ahead of WS-LP in single-shot quality~\cite{abbas2024challenges}. We have not tested whether the multi-shot advantage of WS-LP survives Heavy-Hex routing and gate noise.

Digitized counterdiabatic (CD) terms trade circuit depth against noise~\cite{chandarana2022dcqaoa}. On the noiseless $M=4$ benchmark, two-qubit couplings $Y_p Z_q + Z_p Y_q$ (DC-2q, $p=2$, $224$ CX) give the highest single-shot quality among the quantum ans\"atze ($\mathrm{uAR}=0.516$, $P_{\mathrm{gs}}=0.253$, median $\mathrm{TTS}_{99}=19$). Even with exact two-CNOT synthesis of $\exp[-i\theta(Y_p Z_q + Z_p Y_q)]$, DC-2q doubles the two-qubit gate count relative to single-qubit $Y_p$ rotations (DC-1q). In noisy $M=3, K=4, p=2$ circuits ($120$ vs.\ $60$ CX; Fig.~\ref{fig:fractional_lp_dc}(b)), this overhead produces a crossover at $p_{2q}\approx 2.2\text{--}2.9\times 10^{-3}$, estimated by linear interpolation between the simulated points at $p_{2q}=2\times 10^{-3}$ and $5\times 10^{-3}$. At $p_{2q}=5\times 10^{-3}$, DC-1q outperforms DC-2q on bilinear ($\mathrm{uAR}=0.849$ vs.\ $0.818$) and nonadditive Potts instances ($\mathrm{uAR}=0.741$ vs.\ $0.722$). On the bilinear suite, neither CD variant reaches WS-LP without CD terms ($0.884$).

\section{Discussion and Conclusion}\label{sec:discussion}

We draw four conclusions for frustrated spin systems on $\Delta_K^M$. All four rest on the simulations reported here. First, under finite analog precision ($L=20$), additive or weakly nonadditive cross-price kernels over $K$ tiers can be encoded by penalty-free surjective binary codes ($C_p = 0$) with a bounded Walsh--Hadamard error (Sec.~\ref{sec:walsh}). Second, where penalized codes cannot be avoided, the one-hot ceiling $\alpha_{\max}^{\mathrm{OH}}(K)=2/(K-2)$ decreases with $K$. On symmetric-range hardware it falls below $1$ for $K \ge 5$; with $h_{\max}/J_{\max}=r_h$ it falls below its small-$K$ value $2$ for $K > 2 + r_h$. At $K=4$, domain-wall encoding with the $\alpha_{\mathrm{NF}}^*$ calibration is feasible in all $36$ regimes, and its ceiling does not depend on $K$; we did not test the calibration at larger $K$ (Sec.~\ref{sec:noisefloor}). Third, for global linear constraints on sparse annealers, two-block ADMM replaces dense penalty cliques and slack-bit carry barriers with sparse dual updates. A single embedded iteration keeps the chain-break fraction at or below $0.013\%$ at $\alpha_F=2.0$, but it is feasible in only $50\%$ of runs, and the multi-iteration loop was evaluated only on the logical graph (Sec.~\ref{sec:admm}). Fourth, on simulated Heavy-Hex circuits, compact warm-started two-spin circuits, optionally with single-qubit counterdiabatic rotations, reach higher $\mathrm{uAR}$ than the deeper $XY$-mixer circuits with or without ZNE (Sec.~\ref{sec:qaoa}).

These compilation gains do not imply a quantum speedup~\cite{abbas2024challenges,tasseff2024emerging}. On a single CPU core, exact \texttt{HiGHS}~\cite{huangfu2018highs}, penalty-free Tabu search, and Swap-SA solve the same constrained pricing instances more accurately than two-block ADMM. This agrees with matched-budget benchmarks in which quantum subproblem solvers did not improve ADMM outcomes over classical ones~\cite{hossain2026admm}. Deterministic single-shot LP-argmax also remains ahead of warm-started QAOA on the fractional-LP instances. All results here are classical simulations with a noise model; we did not run on a QPU. Superconducting hardware adds two overheads that we did not model: QPU reprogramming latency between dual ADMM updates, and asymmetric $\lvert 1\rangle \to \lvert 0\rangle$ readout decay beyond our symmetric error model. On physical annealers, unbiased majority-vote decoding should be used so that host-CPU repair does not hide broken chains.

Our model is single-period ($T=1$). Multi-period promotional calendars with menu costs (price change costs), consumer stockpiling, and intertemporal polyhedral constraints are a different optimization problem~\cite{cohen2021multiitem,he2024simplotope}. Two experiments follow from this work. First, runs on D-Wave Zephyr~\cite{boothby2021zephyr} and IBM Heron Heavy-Hex processors~\cite{chamberland2020heavyhex,meliksetian2026landscape} can test surjective codes, \mbox{$\alpha_{\mathrm{NF}}^*$-calibrated} annealing, and warm-started two-spin QAOA under native calibration drift and asymmetric readout. Second, noisy gate-model simulations on $12\text{--}28$ qubits could show whether higher connectivity or native $XY$ interactions move the crossover between compact two-spin circuits and domain-wall $XY$ mixers.

Under linear constraints, mixed-sign discrete pricing is a frustrated multilevel spin system on $\Delta_K^M$. Unbiased chain decoding, shot-matched comparisons of error mitigation, and strong classical baselines were needed to separate compilation gains from post-processing artifacts. The encoding algebra, finite-precision ceilings, constraint splitting, and routing counts derived here also apply formally to other constrained multilevel problems on $\Delta_K^M$, such as discrete portfolio allocation, energy dispatch, and scheduling; we have not tested whether the same trade-offs arise there.

\begin{acknowledgments}
This work was conducted as independent research without external funding, grants, or commercial sponsorship. The author declares no competing financial interests. The author used AI assistants (Claude, Anthropic) for code development, consistency checks of numbers against data files, figure preparation and English language editing. The author designed the study, checked all derivations, code and reported numbers, and takes full responsibility for the content.
\end{acknowledgments}

\section*{Data Availability}

All empirical benchmarks derive from publicly available point-of-sale data, primarily Dominick's Finer Foods (Kilts Center for Marketing, University of Chicago Booth)~\cite{kilts2013dominicks}, with auxiliary sign-structure panels (dunnhumby and UCI Online Retail) obtainable directly from their original public portals and documented in the Supplemental Material~\cite{SupplementalMaterial}. The simulation library (\texttt{qprice\_compile}), benchmark generators, derived numerical elasticity matrices, and reproduction scripts for all figures and tables are openly available on GitHub at \url{https://github.com/alpha7en/quantum_pricing_compilation} and permanently archived on Zenodo at \url{https://doi.org/10.5281/zenodo.24970560} (version~1.0.0; concept DOI for all versions: \url{https://doi.org/10.5281/zenodo.24970559})~\cite{chuklanov2026code}. Source code is licensed under MIT, and derived numerical matrices and benchmark outputs under \texttt{data/} are licensed under CC~BY-NC~4.0.

\bibliographystyle{apsrev4-2}
\emergencystretch=1.5em
\nocite{hoch1995elasticity,dunnhumby2012breakfast,chen2012onlineretail,wilcoxon1945signedrank,holm1979bonferroni}
\bibliography{refs}

\end{document}